\PassOptionsToPackage{dvipsnames}{xcolor}
\documentclass[reprint,aps,pra,twocolumn,superscriptaddress,nofootinbib]{revtex4-2}
\pdfoutput=1
\usepackage{lipsum} 
\usepackage{amsthm}
\usepackage{amssymb}
\usepackage{graphicx}
\usepackage{tikz}
\usepackage{array}
\usepackage{makecell}

\usepackage[utf8]{inputenc}
\usepackage{amsfonts}

\usepackage{footmisc}
\usepackage{bbold}

\usepackage{mathrsfs}
\usepackage{verbatim}
\usepackage{cancel}
\usepackage[caption=false]{subfig}

\usepackage{xcolor}
\usepackage{ragged2e}
\usepackage{halloweenmath} 
\usepackage{curve2e} 
\usepackage{hyperref}
\usepackage{bm}
\usepackage{float}

\newcommand{\ad}{\hat{a}^{\dagger}}

\newcommand{\ket}[1]{\left| {#1}\right\rangle}
\newcommand{\bra}[1]{\left\langle {#1}\right|}
\newcommand{\braket}[2]{\left\langle {#1}\middle|{#2} \right\rangle}
\newcommand{\braAket}[3]{\left\langle {#1}\middle|{#2}\middle|{#3} \right\rangle}

\newcommand{\perm}[1]{\text{perm}\left({#1}\right)}

\begin{document}
\title{Entanglement-enhanced multimode boson bunching}

\author{Léo Pioge}
\affiliation{Centre for Quantum Information and Communication, \'Ecole polytechnique de Bruxelles, CP 165/59, Universit\'e libre de Bruxelles, 1050 Brussels, Belgium}

\author{Nicolas J. Cerf}
\affiliation{Centre for Quantum Information and Communication, \'Ecole polytechnique de Bruxelles, CP 165/59, Universit\'e libre de Bruxelles, 1050 Brussels, Belgium}

\author{Leonardo Novo}
\affiliation{International Iberian Nanotechnology Laboratory (INL), Av. Mestre José Veiga, 4715-330 Braga, Portugal}

\begin{abstract}
Boson bunching is a paradigmatic signature of quantum interference and is typically maximal when photons are indistinguishable in all internal degrees of freedom. This is exemplified by the seminal Hong-Ou-Mandel experiment, in which two identical photons always exit a balanced beam splitter in the same mode. Accordingly, in multiphoton experiments, the probability that all photons exit an interferometer within a given subset of modes has been viewed as an potential experimental witness of indistinguishability, which may be suited for validating large-scale quantum interferometry experiments. Whether such a multimode bunching probability may indeed be always maximal for a product state of fully indistinguishable photons (compared with other -- separable or entangled -- states) is linked to the permanent-on-top conjecture for positive-semidefinite matrices, which was disproved in 2016. As a consequence, it has since been known that there exist counterexamples of partially distinguishable photons that are entangled in their internal degrees of freedom and, yet, are more likely to bunch than fully indistinguishable photons. These counterexamples, however, rely on high-dimensional entangled states, found numerically, obscuring the physical mechanism underlying this effect. Here, we exploit a reformulation of the permanent-on-top conjecture due to Bapat and Sunder -- or more precisely a weaker form due to Pate -- in order to construct simple interferometric scenarios with five polarization-entangled photons exhibiting entanglement-enhanced two-mode bunching. Our setup simply consists of a Fourier interferometer followed by a beam splitter coupled to an ancillary mode. We identify the mechanism responsible for this enhancement, in particular the fact that entanglement in the input state leads to modified suppression laws in the Fourier interferometer. This analysis of entanglement-enhanced bunching in multiphoton interference may open avenues for applications in photonic quantum technologies.     
\\

\end{abstract}

\maketitle
\vspace{-5pt}

\section{Introduction}
\label{sec:Introduction}

As a direct consequence of the symmetrization of the bosonic wave function, identical bosons exhibit an enhanced tendency to occupy the same mode. This phenomenon, commonly referred to as \textit{boson bunching}, constitutes one of the most striking manifestations of multiparticle quantum interference. This behavior is exemplified by the Hong--Ou--Mandel (HOM) effect \cite{HOM}, in which two photons impinge on a balanced beam splitter. In this scenario, destructive interference between the double-transmission and double-reflection amplitudes suppresses events in which one photon exits through each of the two spatial modes, leaving only events where both photons exit through the same spatial mode. Since distinguishability weakens quantum interference, injecting (partially) distinguishable photons in the HOM setting can only decrease the bunching probability. This promotes bunching as a natural signature of indistinguishability in quantum interference experiments.

Since multiphoton interference lies at the core of several quantum optical technologies, including boson sampling, photonic quantum computing, quantum communication, and quantum metrology \cite{aaronson2011computational,BrodPhotonic2019,KLM,Romero2025,Wang_2019,pelucchi2022potential,Polino2020}, the consequence of partial distinguishability has been extensively investigated in scenarios involving many photons and multiple modes~\cite{tichy2015_partial_distinguishability,shchesnovich2015partial,shchesnovich2015tight,Englbrecht2024}. In particular, the effect of distinguishability on \textit{multimode bunching} has been considered in Ref.~\cite{shchesnovich2016universality} (where it was called generalized bunching). The probability of multimode bunching amounts to summing up the probabilities of the events where all bosons are detected within a given subset of spatial modes instead of a single one, which may enable better experimental statistics. This naturally raises the question of whether multimode bunching probabilities remain a reliable signature of indistinguishability beyond the HOM scenario, which is an important issue in the context of the validation of boson sampling experiments \cite{shchesnovich2016universality,anguita2025experimentalvalidationbosonsampling,shchesnovich2026marginalbunchingtextitinsitu}.

In Ref.~\cite{shchesnovich2016universality}, a connection was established between multimode bunching and the Permanent-On-Top (POT) conjecture, which is a mathematical statement formulated by Soules~\cite{Soules1966} concerning the permanent of positive semidefinite matrices.
Hence, combined with the specific $5\times 5$ counterexample to the POT conjecture that was numerically identified in Ref.~\cite{shchesnovich2016permanent}, such a connection implies the existence of an entangled state of five partially distinguishable photons whose multimode bunching probability exceeds that of a product state of fully indistinguishable photons for a specific interferometer and subset of output modes~\cite{shchesnovich2016universality}.

Although such an enhancement is remarkable, we note that it requires an entangled input state and hence, conceptually, it differs from the paradigm behind the HOM effect as well as most common multiphoton interferometric scenarios, e.g., boson sampling, where the input is a product state of independent single photons. In those cases, all correlations among photons arise within the interferometer and it is therefore natural to expect that bunching is maximal when all photons are indistinguishable, as in the HOM setting.  
In contrast, with an entangled state, it is well known that bosons can, in principle, simulate any particle statistics, including fermionic statistics. In this sense, an entangled state is more likely to exhibit enhanced bunching than a product state.
Nevertheless, the occurrence of enhanced bunching even for product states, now referred to as \textit{anomalous bunching}, was unexpectedly observed in Ref.~\cite{bosonbunching}. Building on counterexamples to another conjecture on matrix permanents due to Bapat and Sunder, a product state of seven partially distinguishable photons was proven to exhibit a higher two-mode bunching probability than seven fully indistinguishable photons. Subsequent works explored this phenomenon in experimentally relevant regimes (e.g., boson sampling) and concluded that anomalous bunching can even occur with eight photons that are nearly indistinguishable \cite{pioge2023anomalous} as well as sixteen photons whose partial distinguishability is due to small time delays \cite{pioge2026validation}. Several interferometric configurations in which anomalous bunching is excluded were also identified in Refs.~\cite{geller2025,pioge2026validation}, while the extension to lossy interferometers was investigated in Ref.~\cite{ikuta2026lossinducedanomalousgeneralizedbunching}\footnote{Ref.~\cite{ikuta2026lossinducedanomalousgeneralizedbunching} considers the \textit{conditional} bunching probability, namely the probability that all photons are detected within a subset of output modes, conditioned on the survival of all photons. Scenarios starting from two photons were identified in which partially distinguishable photons exhibit a larger conditional bunching probability than fully indistinguishable photons. It must be stressed that such a conditioning modifies the notion of enhanced bunching and the setup considered in Ref.~\cite{ikuta2026lossinducedanomalousgeneralizedbunching} does not exhibit anomalous bunching according to our definition.}.


The aim of the present work is to revisit the entangled scenario more thoroughly and address questions about entanglement-enhanced bunching that were left open in Refs.~\cite{shchesnovich2016universality,shchesnovich2016permanent} by leveraging on a reformulation of the POT conjecture due to Bapat and Sunder~\cite{bapat1986extremal}. In particular, starting from a weak version of the latter conjecture due to Pate~\cite{pate2008permanental}, we identify an explicit interferometer and a simple five-photon entangled state exhibiting a larger multimode bunching probability than five fully indistinguishable photons. Furthermore,  we uncover the physical mechanism responsible for this enhancement, thereby paving the way toward its first possible experimental demonstration (the interference of five photons would be sufficient to reveal this effect). 

The paper is structured as follows. In Section~\ref{sec:Preliminaries}, we lay down some preliminaries on multimode boson bunching and suppression laws in Fourier interferometers. In Section~\ref{sec:refomulation_POT}, we introduce an alternative procedure to that of Ref.~\cite{shchesnovich2016permanent} for constructing a physical state exhibiting enhanced bunching, relying on the reformulation of the  POT conjecture. This approach substantially reduces the number of terms required in the input-state superposition. In Section~\ref{sec:Anomalous_bunching_with_5_particles}, building on the analytical form of a counterexample to Pate's conjecture due to Tran~\cite{Tran_2022}, we identify an explicit entangled state of five photons, whose internal states are encoded in polarization, together with a specific interferometer, consisting of a four-mode Fourier interferometer followed by a beam splitter. The resulting configuration yields a larger probability for all photons to bunch within two output modes than that of fully indistinguishable photons. This configuration also produces a 2.6 times larger enhancement than the counterexample of Ref.~\cite{shchesnovich2016permanent}. We then provide a physical interpretation of the mechanism responsible for this enhancement. In Section~\ref{sec:Scaling and mechanism}, we generalize our interferometric configuration to an arbitrary number of photons and modes, resulting in a bunching probability exceeding that of fully indistinguishable photons by at most a factor of two. Finally, in Section~\ref{sec:Overcome_the_linear scaling}, we overcome this scaling limitation by injecting multiple photons into a single mode, allowing this enhancement factor to grow at least linearly with the number of photons.

\section{Preliminaries}
\label{sec:Preliminaries}
\subsection{Boson bunching and the Permanent-On-Top conjecture}

\begin{figure}[t]
    \centering
    \includegraphics[width = 0.47
    \textwidth]{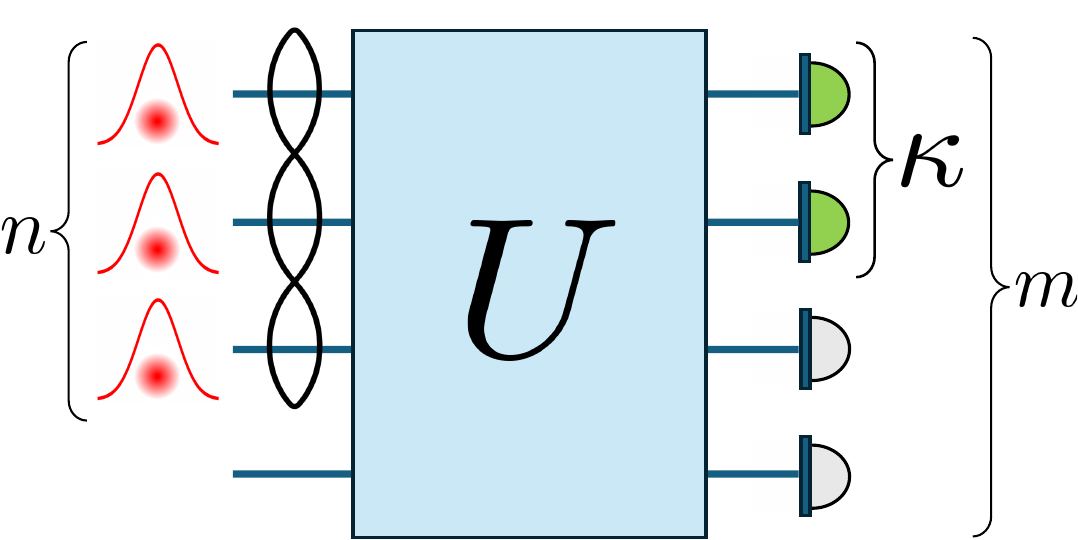}
    \caption{\justifying An $n$-photon state enters an $m$-mode linear interferometer $U$. The internal states of the photons---such as polarization or frequency---may be entangled, whereas the spatial state is fixed to one single photon in each of the first $n$ modes of the interferometer in every term of the superposition. This work focuses on the probability $P^\kappa$ that all photons are measured together within a subset $\kappa$ of the output spatial modes of the interferometer.} 
\label{fig:generalInterferometer}
\end{figure}

Throughout this work, we consider a pure $n$-photon state injected into an $m$-mode linear interferometer (with $m\ge n$). The spatial input configuration is fixed: one photon is injected into each of the first $n$ input spatial modes. Each photon carries two types of degrees of freedom: a spatial degree of freedom, corresponding to the different ports of the interferometer, and some internal degrees of freedom, which include all remaining photonic variables such as polarization, time delay, frequency, or orbital angular momentum. We assume that the single-photon Hilbert space factorizes as
$\mathcal{H}=\mathcal{H}_{s}\otimes \mathcal{H}_{int}$, where $\mathcal{H}_{s}$ and $\mathcal{H}_{int}$ denote the single-photon spatial and internal Hilbert spaces, respectively. Distinguishability arises from photons occupying different internal modes (for example, a horizontally polarized photon is distinguishable from a vertically polarized photon). At the output of the interferometer, we assume that photo-counting detectors resolve the spatial modes of the photons, but are insensitive to the internal modes. Our main quantity of interest in this work is the multimode bunching probability $P^\kappa$, namely the probability that all $n$ photons are detected within a prescribed subset $\kappa$ of spatial output modes, regardless of their internal states; see Fig.~\ref{fig:generalInterferometer}.

 In the setting considered here, the internal state of the photons may be entangled, while the spatial input pattern remains fixed to one single photon in each of the first $n$ spatial modes. A general input state of this form can be written as
\begin{equation}
\label{eq:input_state}
\ket{\Psi^{\mathrm{in}}}=\sum_{{\bm{j}\in\mathcal{J}}} C_{\bm{j}}\prod_{i=1}^{n}\hat{a}^{\dagger}_{i,\phi_{j_i}}\ket{0}, 
\end{equation}
where $\mathcal{J}$ is a set of vectors $\bm{j}=(j_1,\ldots,j_n)$ of dimension $n$,  each vector $\bm{j}$ describing an assignment of internal states to the $n$ photons and being associated with amplitude $C_{\bm{j}}$. 
The operator $\hat{a}^{\dagger}_{i,\phi_{j_i}}$ creates a photon in spatial mode $i$ and internal mode $\phi_{j_i}$. The internal state can be entangled when the set $\mathcal{J}$ contains at least two vectors.
The effect of the interferometer $U$ on $\ket{\Psi^{\mathrm{in}}}$ is modeled by an $n$-photon unitary operator $\hat{U}$ such that
\begin{equation}
    \hat{U}\hat{a}^{\dagger}_{i,\phi_{j_i}}\hat{U}^{\dagger}= \sum_{k=1}^{m}U_{k,i}\,\, \hat{a}^{\dagger}_{k,\phi_{j_i}}\quad \forall i, \bm{j}.
\end{equation}
The interferometer has therefore no effect on the internal state of the photon.

Motivated by the use of multimode bunching in protocols for validating boson samplers, the question of which internal states maximize the multimode bunching probability $P^\kappa$, summing over all internal states, was raised in Ref.~\cite{shchesnovich2016universality}. Fully indistinguishable particles are a natural candidate, since they maximize the bunching probability in the HOM effect. To address this question, it is useful to introduce the $n\times n$ positive semidefinite Hermitian (p.s.d.h.) matrix $H$, defined by
\begin{equation}
\label{eq:def_of_H}
H_{i,j}=\sum_{k\in\kappa} U_{k,i}^* U_{k,j},\quad \forall i,j,
\end{equation} 
which corresponds to the subnormalized spatial distinguishability matrix  conditioned on the projection onto the output subset $\kappa$ \cite{pioge2026unified}. We also introduce its  Schur power matrix $\pi(H)$, i.e., the $n!\times n!$ matrix indexed by the permutations in the symmetric group $S_{n}$ such that 
\begin{equation}
    \pi_{\epsilon,\sigma}(H)=\prod_{i=1}^{n}H_{\epsilon(i),\sigma(i)}\quad \forall \epsilon,\sigma\in S_n.
\end{equation}
Fully indistinguishable particles were shown in Ref.~\cite{shchesnovich2016universality} to maximize $P^\kappa$ for any interferometer $U$ and any subset $\kappa$ of output modes (hence for any $H$), if and only if 
\begin{equation}
\label{eq:equality in POT}
    \lambda_{\max}(\pi(H))=\perm{H},
\end{equation}
 where $\lambda_{\max}(\pi(H))$ denotes the largest eigenvalue of $\pi(H)$. Here, $\perm{H}$ denotes the permanent of the matrix $H$ and corresponds to the multimode bunching probability of fully indistinguishable photons~\cite{shchesnovich2016universality}. It can be shown to be an eigenvalue of $\pi(H)$ associated with an eigenvector whose components are all equal \cite{zhang2016}. The question therefore reduces to determining whether $\pi(H)$ can have another eigenvalue larger than $\perm{H}$. In Ref.~\cite{shchesnovich2016permanent}, it was proven that equality \eqref{eq:equality in POT} always holds for single-mode bunching (i.e., when $H$ has rank one). Consequently, the single-mode bunching probability is necessarily maximal in the case of fully indistinguishable bosons. The corresponding calculation is detailed in Appendix~\ref{app:single_mode_is_maximized} for completeness.

Whether this result extends from single-mode to multimode boson bunching is a more subtle question. As shown in Ref.~\cite{shchesnovich2016universality}, this physical statement is equivalent to the POT conjecture, a mathematical conjecture concerning p.s.d.h. matrices,\\

\noindent \textbf{Permanent-On-Top (POT) Conjecture:}\\
\textit{Let $A$ be an $n\times n$ positive semidefinite Hermitian matrix. Then } 
\begin{equation}
\lambda_{\max}(\pi(A))= \perm{A}.
\end{equation}

The conjecture was originally formulated by Soules in his PhD dissertation \cite{Soules1966} as a potential approach to proving the Lieb permanental dominance conjecture \cite{lieb1966}, an important open mathematical problem that has motivated extensive research. For a broader overview of the mathematical aspects of these conjectures, we refer the reader to Refs.~\cite{zhang2016,Wanless}. Fifty years after the original formulation of the POT conjecture, a first counterexample was identified numerically in Ref.~\cite{shchesnovich2016permanent} by constructing a $5\times 5$ matrix $A$ for which the ratio $R=\lambda_{\max}\big(\pi(A)\big)/\perm{A}\approx1.0168$. Later, an analytical counterexample to the conjecture was displayed in Ref.~\cite{Tran_2022}. Through the connection between the mathematical and physical problems, these counterexamples imply the existence of (entangled) internal states of input photons leading to a larger multimode bunching probability than indistinguishable photons.

\subsection{Suppression laws for entangled photons in Fourier interferometers}
\label{sec:Suppression_laws}

In Sections~\ref{sec:Anomalous_bunching_with_5_particles} and~\ref{sec:Scaling and mechanism}, we will analyze the propagation of entangled photons through linear interferometers leading to multimode bunching probabilities that exceed those of fully indistinguishable photons. The corresponding calculations exploit forbidden transitions in Fourier interferometers, commonly referred to as suppression laws~\cite{Tichy_2010,crespi15,Viggianiello_2018,dittel2018totally}. In order to prepare the grounds for this, we first derive the suppression law relevant to a $q$-photon entangled state $\ket{\Psi^{\mathrm{in}}}$ entering a $q$-mode Fourier interferometer, following the procedure of Ref.~\cite{novo2026native}.  We first introduce the function
\begin{equation}
f(\bm{s})= \sum_{j=0}^{q-1} j \, s_j ~(\text{mod}~q ),
\end{equation}
where $\bm{s}=(s_0,\ldots,s_{q-1})$ denotes the occupation vector of the output modes of the Fourier interferometer, with $s_j$ being the number of photons occupying the spatial output mode $j$. The value of $f(\bm{s})$ determines which output configurations are allowed due to the symmetry of the Fourier interferometer. In particular, for $q$ indistinguishable single photons entering a $q$-mode Fourier interferometer, any output configuration $\bm{s}$ satisfying $f(\bm{s})\neq 0$ has vanishing probability~\cite{Tichy_2010,dittel2018totally}. 

We denote by $P_j$ the probability of measuring an output configuration satisfying $f(\bm{s})=j$,  $\forall j\in \{0,\ldots,q-1\}$. 
To relate these probabilities to the symmetry of the input state, we introduce the cyclic shift operator $\hat{C}$ such that
\begin{equation}
    \hat{C} \ad_{i,\phi}\hat{C}^{\dagger}=\ad_{(i+1),\phi} ,\quad \forall\phi, \forall i\in\{0,\ldots, q-1\},
\end{equation}
where the spatial indices $i$ are taken modulo $q$. We then define the expectation value of its $k$-th power in the input state $\ket{\Psi^{\mathrm{in}}}$ as
\begin{equation}
X_k = \bra{\Psi^{\mathrm{in}}}\hat{C}^k\ket{\Psi^{\mathrm{in}}}, \quad \forall k\in \{0,\ldots,q-1\}.
\end{equation}
Theorem~1 of Ref.~\cite{novo2026native} relates these expectation values to the probabilities $P_j$ through a Fourier transform, namely
\begin{equation}
P_j = \frac{1}{q} \sum_{k=0}^{q-1}\omega^{-jk} X_k, 
\end{equation}
where $\omega=e^{2\pi \mathrm{i}/q}$ is the $q$th root of unity.
A product state of indistinguishable photons is invariant under the application of the cyclic shift, i.e., $\hat{C}\ket{\Psi^{\mathrm{in}}} = \ket{\Psi^{\mathrm{in}}}$, which implies that $P_0=1$ so that any outcome $\bm{s}$ such that $f(\bm{s})\neq 0$ is suppressed. If we allow for entanglement in the input state, it is possible to find other eigenstates of the cyclic shift operator, which give rise to other sets of events that are suppressed. More precisely, we can formulate the following generalized suppression laws.  \\

\noindent \textbf{Suppression laws for entangled states:}\\
    \textit{Consider a (product or entangled) input state $\ket{\Psi^{\mathrm{in}}}$ entering a $q$-mode  Fourier interferometer and satisfying $\hat{C}\ket{\Psi^{\mathrm{in}}}=\omega^{l}\ket{\Psi^{\mathrm{in}}}$, with $\omega=e^{2\pi \mathrm{i}/q}$ and $l\in \{0,\ldots,q-1\}$. Then, $P_l=1$ so that any outcome $\bm{s}$ such that $f(\bm{s}) \neq l$ is suppressed.}\\
    
This result generalizes the case $l=0$  (Corollary~1 of Ref.~\cite{novo2026native}), and recovers the suppression law for a product of indistinguishable particles derived in Ref.~\cite{Tichy_2010}. Interestingly, the \emph{shifted} suppression laws (for $l\ne 0$) play a role in the explanation of the mechanism behind the entanglement-enhanced boson bunching effects discussed later in this work. Indeed, for a finite number of photons, the states $\ket{\Psi^{\mathrm{in}}}$ satisfying $\bra{\Psi^{\mathrm{in}}}\hat{C}\ket{\Psi^{\mathrm{in}}}=\omega^{l}$ with $l\ne 0$ can only be realized with entangled states.  
This is because, for product states, the complex value of $ \bra{\Psi^{\mathrm{in}}}\hat{C}\ket{\Psi^{\mathrm{in}}} = r e^{i \eta}$ is restricted to a specific region in the complex plane, where the radius $r$ is strictly smaller than 1 for any $\eta\neq 0$ \cite{pratapsi2025elementary}.

\section{Entanglement-enhanced multimode bunching}
\label{sec:refomulation_POT}

Given a matrix $H$ that violates the POT conjecture, constructing the corresponding unitary using Eq.~\eqref{eq:def_of_H} is straightforward, as shown in Refs.~\cite{bosonbunching,pioge2023anomalous}. By contrast, constructing a simple entangled state that realizes the violation is more involved. In Appendix~III of Ref.~\cite{shchesnovich2016universality}, a procedure is described for constructing such an input state from an eigenvector of $\pi(H)$ associated with its largest eigenvalue exceeding $\perm H$. However, it requires  a superposition over $n!$ elements in Eq.~\eqref{eq:input_state}, where each photon can occupy one out of $n$ orthogonal internal modes. For the counterexamples of Refs.~\cite{shchesnovich2016permanent,Tran_2022}, this would yield a five-photon entangled state containing $120$ superposition terms, constituting a major obstacle to the experimental observation of the effect. We therefore introduce an alternative procedure for constructing input states with significantly fewer terms in the superposition. To this end, we first derive an alternative expression for the bunching probability of an entangled state to that presented in Ref.~\cite{shchesnovich2016universality}.

\subsection{Reformulation of the bunching probability}

To derive the bunching probability of an entangled state, we first expand the internal state of each photon in an orthonormal basis $\{\ket{h}\}$ of $\mathcal{H}_{int}$, with $h\in\{1, \cdots,L\}$, and use this expansion to rewrite the input state~\eqref{eq:input_state} as a linear combination of orthonormal terms. Each term corresponds to some internal-state configuration, which specified by two pieces of information: the number of photons occupying each internal basis state $\ket{h}$ and the spatial input modes occupied by these photons. Before rewriting the input state explicitly as a sum of these terms, let us explain our notation. We first define the internal occupation vector $\bm{r}=(r_1,\ldots,r_L)$, where $r_h$ denotes the number of particles occupying each internal state~$\ket{h}$ with $h\in\{1, \cdots,L\}$. The resulting set of admissible internal occupation vectors is thus defined as
\begin{equation}
\mathcal{R}_{n}
=
\left\{
\bm{r}=(r_1,\ldots,r_L)\in\mathbb{N}^L
\,\middle|\,
\sum_{h=1}^L r_h=n
\right\}.
\end{equation}
This notation is simply illustrated with a three-photon example in which distinguishability arises from polarization ($L=2$). In this example, the orthonormal internal basis is $\{\ket{H},\ket{V}\}$, and the set of admissible internal occupation vectors is
\begin{equation}
\mathcal{R}_{3}
=
\{(3,0),(2,1),(1,2),(0,3)\}.
\end{equation}
For instance, the internal occupation vector $\bm{r}=(2,1)$ corresponds to configurations with two horizontally polarized photons and one vertically polarized photon. 

To complete the definition of a configuration, we still need to specify which spatial input modes are occupied by the photons of each polarization. In general, in order to specify this spatial assignment for each $\bm{r}$, we define the assignment vector
\begin{equation}
\bm{\alpha}=(\alpha_1,\ldots,\alpha_L),
\end{equation}
whose components $\alpha_h$ are pairwise disjoint subsets of $\{1,\ldots,n\}$ satisfying $|\alpha_h|=r_h$ for every $h\in\{1,\ldots,L\}$. Here, $\alpha_h$ identifies the spatial input modes occupied by photons in the internal state $\ket{h}$. We define $\mathcal{A}_{\bm{r}}$ as the set of all possible spatial assignment vectors $\bm{\alpha}$ for a given ${\bm{r}}$. In the above three-photon example, the set $\mathcal{A}_{\bm{r}}$ associated with $\bm{r}=(2,1)$ contains the three vectors
\begin{equation}
\big(\{1,2\},\{3\}\big),\qquad
\big(\{1,3\},\{2\}\big) ,\qquad
\big(\{2,3\},\{1\}\big) .
\end{equation}
For example, $\bm{\alpha}=\big(\{1,2\},\{3\}\big) $ represents the configuration in which the two horizontally polarized photons enter the first two spatial input modes of the interferometer, while the vertically polarized photon enters the third spatial input mode.

With this notation, a general input state of the form given in Eq.~\eqref{eq:input_state} can be rewritten as
\begin{equation}
\label{eq:input_state_reformulation_POT}
\ket{\Psi^{\rm in}}
=
\sum_{\bm{r}\in\mathcal{R}_{n}}
\sum_{\bm{\alpha}\in\mathcal{A}_{\bm{r}}}
C_{\bm{\alpha}}
\prod_{i=1}^n
\hat{a}^{\dagger}_{i,\phi_i^{\bm{\alpha}}}
\ket{0},
\end{equation}
where $\ket{\phi_i^{\bm{\alpha}}}=\ket{h}$ whenever $i\in\alpha_h$. The two summations run over all possible internal-state configurations, each being weighted by an amplitude coefficient $C_{\bm{\alpha}}$.

As shown in Appendix~\ref{app:Pate_conj}, this decomposition yields a simple expression for the multimode bunching probability in $\kappa$, namely
\begin{equation}
\label{eq:general_bunching_proba}
P^{\kappa}
=
\sum_{\bm{r}\in\mathcal{R}_n}\bm{C}^{\bm{r}\,\dagger} ~ \mathscr{C}^{\bm{r}}(H) ~ \bm{C}^{\bm{r}}.
\end{equation}
Here, $\bm{C}^{\bm{r}}$ is a column vector of dimension 
\begin{equation}
d_{\bm r}\equiv \left|\mathcal{A}_{\bm{r}} \right|=\frac{n!}{\prod_{h=1}^{L} r_h!} ,    
\end{equation} 
whose components are the coefficients $C_{\bm{\alpha}}$ of the spatial assignment vectors $\bm{\alpha}$ associated with the internal occupation vector $\bm{r}$, while $\mathscr{C}^{\bm{r}}(H)$ is a $d_{\bm r}\times d_{\bm r}$ matrix whose rows and columns are indexed by the spatial assignment vectors $\bm{\alpha}$ associated with $\bm{r}$, which is defined as
\begin{equation}
\label{eq:def:C^r}
\mathscr{C}^{\bm{r}}_{\bm{\alpha},\bm{\beta}}(H)
=
\prod_{h=1}^{L}\perm{H[\alpha_h,\beta_h]},\quad \forall\bm{\alpha},\bm{\beta} \in \mathcal{A}_{\bm{r}}.
\end{equation}
The matrix $H[\alpha_h,\beta_h]$ denotes the $r_h \times r_h$ submatrix of $H$ obtained by retaining only the rows in $\alpha_h$ and the columns in $\beta_h$, with the convention that, when $r_h=0$, the permanent of the corresponding empty submatrix equals $1$. Crucially, Eq.~\eqref{eq:general_bunching_proba} decomposes the bunching probability into a sum over distinct internal occupation vectors $\bm{r}$, with contributions from different vectors not interfering with one another.

In the above three-photon example, choosing the vectors $\bm{\alpha}=\big(\{1,2\},\{3\}\big) $ and $\bm{\beta}=\big(\{1,3\},\{2\}\big) $ belonging to the set $\mathcal{A}_{\bm{r}}$ associated with ${\bm r}=(2,1)$, the corresponding matrix element of $ \mathscr{C}^{\bm{r}}$ is
\begin{equation}
    \mathscr{C}^{\bm{r}}_{\bm{\alpha},\bm{\beta}}
    =
    \perm{H[\{1,2\},\{1,3\}]}  H_{3,2},
\end{equation}
where $\perm{H[\{1,2\},\{1,3\}]}$ denotes the permanent of the $2\times 2$ submatrix of $H$ obtained by retaining the first two rows and the first and third columns.

\subsection{Enhanced bunching probability}

In order to investigate entanglement-enhanced bunching, we need first to properly define our benchmark, that is, the bunching probability of fully indistinguishable bosons. In this case $L=1$, so that $\mathcal{R}_n=\{(n)\}$ and, for the vector ${\bm r}=(n)$, we have $\mathcal{A}_{\bm{r}}=\left\{\big(\{1,\ldots,n\}\big) \right\}$. Thus, the only matrix $\mathscr{C}^{\bm{r}}(H)$ appearing in Eq.~\eqref{eq:general_bunching_proba} has a single entry. Since the only possibility is $\alpha=\beta=\{1,\ldots,n\}$, this entry is simply the permanent of the full matrix $H$. Hence, Eq.~\eqref{eq:general_bunching_proba} confirms the known fact that the multimode bunching probability of fully indistinguishable bosons is $P^\kappa=\perm{H}$.

Incidentally, we note that this fully indistinguishable state is not the only internal state for which $P^{\kappa}=\perm{H}$ as soon as we allow for entangled states.  Indeed, using the Laplace expansion of the permanent, one can show that, for any $\bm{r}$ and any matrix $H$, $\perm{H}$ is an eigenvalue of $\mathscr{C}^{\bm{r}}(H)$ associated with an eigenvector whose components are all equal. Thus, for a fixed~$\bm{r}$, any internal state with equal coefficients $C_{\bm{\alpha}}$ across all $\bm{\alpha}\in\mathcal{A}_{\bm{r}}$ has bunching probability $\perm{H}$. Such states are invariant under permutations of the internal states, e.g., the entangled two-photon state
\begin{equation}
\label{eq:state_inv}
\ket{\Psi^{\mathrm{in}}}
=
\frac{1}{\sqrt{2}}
\left(
\hat{a}_{1,H}^{\dagger}\hat{a}_{2,V}^{\dagger}
+
\hat{a}_{1,V}^{\dagger}\hat{a}_{2,H}^{\dagger}
\right)
\ket{0}.
\end{equation}
In other words, all entangled internal states that are invariant under particle permutations lead to a multimode bunching probability $P^\kappa=\perm{H}$.
This fact corroborates a more general property, namely that all internal states that are fully symmetric under particle permutations are operationally indistinguishable from fully indistinguishable particles in passive linear-optical experiments followed by particle-number detection~\cite{Englbrecht2024}.

Starting from Eq.~\eqref{eq:general_bunching_proba}, we can now derive a condition under which an internal state exhibits a larger bunching probability $P^\kappa$ than fully indistinguishable particles (or entangled particles living in the fully symmetric space). Since states associated with different internal occupation vectors $\bm{r}$ do not interfere, to obtain a bunching probability $P^\kappa>\perm{H}$ it is enough to find a matrix $H$ for which there exists an internal occupation vector $\bm{r}^{*}\in\mathcal{R}_n$ such that
\begin{equation}
\label{eq:condition-for-enhancement}
\lambda_{\max}\left(\mathscr{C}^{\bm{r}^{*}}(H)\right)>\perm{H}.
\end{equation}
For such a matrix $H$ and vector $\bm{r}^{*}$, we denote by $\bm{v}_{\max}$ the normalized eigenvector of $\mathscr{C}^{\bm{r}^{*}}(H)$ associated with its largest eigenvalue. Setting $\bm{C}^{\bm{r}^{*}}=\bm{v}_{\max}$ and $\bm{C}^{\bm{r}}=0$ for all coefficients $\bm{C}^{\bm{r}}$ with $\bm{r}\neq\bm{r}^{*}$ then gives the input state
\begin{align}
\label{eq:input_vmax}
\ket{\Psi^{\mathrm{in}}}
&=
\sum_{\bm{\alpha}\in\mathcal{A}_{\bm{r}^*}}
\left(\bm{v}_{\max}\right)_{\bm{\alpha}}
\prod_{i=1}^n
\hat{a}^{\dagger}_{i,\phi_i^{\bm{\alpha}}}
\ket{0},
\end{align}
which, by Eq.~\eqref{eq:general_bunching_proba}, yields the bunching probability
\begin{equation}
P^{\kappa}
=
\lambda_{\max}\left(\mathscr{C}^{\bm{r}^*}(H)\right). 
\end{equation}
By construction, the entangled input state \eqref{eq:input_vmax} will thus lead to a higher multimode bunching probability than the state of fully indistinguishable photons as soon as condition \eqref{eq:condition-for-enhancement} is realized.

\subsection{Reformulation of the POT conjecture}

In the rest of this paper, we will build on the fact that condition \eqref{eq:condition-for-enhancement} can be related to a reformulation of the POT conjecture, originally proposed by Bapat and Sunder~\cite{bapat1986extremal}, which simplifies the derivations.\\

\noindent \textbf{Reformulation of POT conjecture:}\\
\textit{Let $A$ be an $n\times n$ positive semidefinite Hermitian matrix. Then, for every integer $L\in\{1,\ldots,n\}$ and every vector of nonnegative integers $\bm{r}=(r_1,\ldots,r_L)$ satisfying $\sum_{h=1}^{L} r_h=n$, we have\footnote{In the mathematical statement of the conjecture, it suffices to consider $L\leq n$, although the physical internal space may have dimension $L>n$. Indeed, since the entries of $\bm r$ are nonnegative integers summing to $n$, at most $n$ of them are nonzero. Omitting the zero entries leaves $\mathscr{C}^{\bm r}(A)$ unchanged up to a relabeling of its rows and columns.}}
\begin{equation}
\label{eq:reformulation-POT-conjecture}
\lambda_{\max}\left(\mathscr{C}^{\bm{r}}(A)\right)=\perm{A},
\end{equation}
\textit{where $\mathscr{C}^{\bm{r}}(A)$ is the matrix defined in Eq.~\eqref{eq:def:C^r}, whose rows and columns are indexed by all ordered partitions of $\{1,\ldots, n\}$ into $L$ (possibly empty) subsets of respective sizes $(r_1,\cdots,r_L)$.  }

\medskip

The existence of an entangled state whose bunching probability exceeds that of fully indistinguishable bosons is therefore equivalent to a violation of this reformulation of the POT conjecture. Importantly, this reformulation and, in particular, the construction in Eq.~\eqref{eq:input_vmax}, make the physical realization of a counterexample state much simpler. Indeed, the resulting entangled state contains only $d_{\bm{r}^*}=n!/(\prod_{h=1}^{L} r^{*}_h!)$ terms in the superposition, instead of the $n!$ terms, as required by the original construction. This reduction substantially simplifies the preparation of the input state. From a computational perspective, the reformulation also facilitates the numerical search for counterexamples to the POT conjecture, since, for a fixed $\bm{r}$, it involves a $d_{\bm r}\times d_{\bm r}$ matrix $\mathscr{C}^{\bm{r}}(H)$ instead of the $n!\times n!$ Schur power matrix $\pi(H)$.



If we restrict to $L<n$ in Eq.~\eqref{eq:reformulation-POT-conjecture}, we obtain a weaker conjecture than the POT conjecture. A particularly interesting subcase, which will happen to be sufficient for our needs, is obtained when $L=2$. This subcase was first formulated by Pate~\cite{pate2008permanental} and will henceforth be referred to as Pate's conjecture.

\medskip
\noindent
\textbf{Pate's conjecture:}\\
\textit{
\noindent Let $A$ be an $n\times n$ positive semidefinite Hermitian matrix. Then, for every $k\in\{0,\ldots,n\}$, we have\footnote{For $k=1$, Eq.~\eqref{eq:Patesconjecture} reduces to another conjecture of Bapat and Sunder~\cite{bapat1986extremal}, which states that $\lambda_{\max}(F)=\perm{A}$, with $F_{ij}=A_{ij} \,\perm{A(i,j)}$,  where $A(i,j)$ denotes the $(n-1)\times(n-1)$ submatrix of $A$ obtained by deleting the $i$th row and the $j$th column. The violation of this conjecture has been used to prove the existence of anomalous bunching with product states in an infinitesimal neighborhood of the fully indistinguishable state \cite{pioge2023anomalous}.}} 
\begin{equation}
\label{eq:Patesconjecture} \lambda_{\max}(\mathscr{C}^{(n-k,k)}(A))=\perm{A}, 
\end{equation}
\textit{where $\mathscr{C}^{(n-k,k)}(A)$ is the matrix defined in Eq.~\eqref{eq:def:C^r} with $\bm{r}=(n-k,k)$, whose rows and columns are indexed by all ordered bipartitions of $\{1,\ldots, n\}$, i.e., ordered partitions into two subsets of respective sizes $(n-k,k)$.}

\medskip

Notably, all counterexamples to the POT conjecture considered in Refs.~\cite{drury2016,drury2018,Math_paper,shchesnovich2016permanent,Tran_2022} are also counterexamples to Pate's conjecture ($L=2$). Hence, the corresponding violations can be realized using a two-dimensional internal degree of freedom, such as photon polarization. The resulting input state is a superposition of at most $d_{\bm{r}^*}=\binom{n}{k}$ terms. In what follows, we exploit the simple structure of the analytical counterexample to Pate's conjecture presented in Ref.~\cite{Tran_2022} to construct an explicit optical counterexample, that is, an entangled polarization state which beats the product state of indistinguishable photons.

\section{A five-photon realization of entanglement-enhanced bunching}
\label{sec:Anomalous_bunching_with_5_particles}

\begin{figure}[t]
    \centering
    \includegraphics[width = 0.5\textwidth]{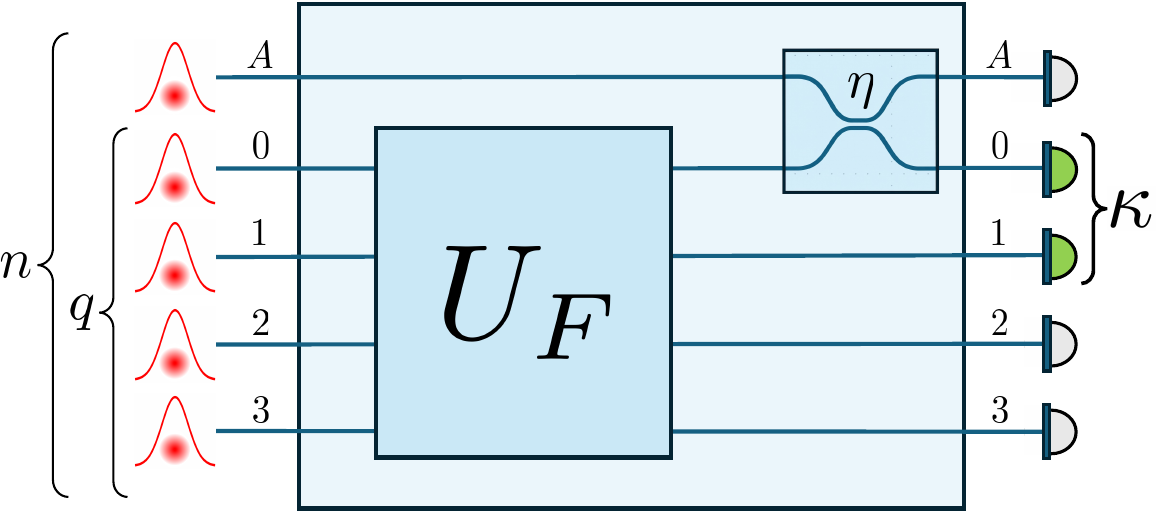}
    \caption{\justifying 
Five-mode linear interferometer which realizes entanglement-enhanced boson bunching.  One photon is injected into each spatial mode $A,0,1,2,3$, while the joint polarization state of the five photons is entangled according to Eq.~\eqref{eq:input_stat_5_photons}. The modes $0,1,2,3$ first undergo a four-mode Fourier interferometer $U_{\mathrm{F}}$, while the auxiliary mode $A$ bypasses this stage. Then, a beam splitter of transmittance $\eta$ couples mode $A$ to the output mode $0$ of the Fourier interferometer. We consider two-mode bunching in the subset $\kappa=\{0,1\}$ of output modes, indicated by the green detectors. Remarkably, the entangled input state yields a larger bunching probability than the state of five fully indistinguishable photons. The same construction naturally generalizes to $n=q+1$ photons by replacing the four-mode Fourier interferometer with a $q$-mode Fourier interferometer acting on modes $0,\ldots,q-1$, while keeping the additional mode $A$ coupled to output mode $0$ by the beam splitter.
}
\label{fig:Counterexample_Interferometer}
\end{figure}

We now present a concrete counterexample to Pate's conjecture involving the (currently known) smallest number of photons for which the entanglement of the internal states enhances the probability of multimode bunching. We focus on an adapted version of the counterexample to the POT conjecture introduced in Ref.~\cite{Tran_2022} which, as we will see, leads to a simple interferometer where the mechanism responsible for the enhancement can be analyzed explicitly. Specifically, we consider the $5\times 5$ positive semidefinite matrix $H=M^{\dagger}M$, with
\begin{equation}
\renewcommand{\arraystretch}{2}
M=
\begin{pmatrix}
\sqrt{1-\eta} & \dfrac{\sqrt{\eta}}{2} & \dfrac{\sqrt{\eta}}{2} & \dfrac{\sqrt{\eta}}{2} & \dfrac{\sqrt{\eta}}{2} \\
0 & \dfrac{1}{2} & \dfrac{\omega}{2} & \dfrac{\omega^{2}}{2} & \dfrac{\omega^{3}}{2}
\end{pmatrix},
\end{equation}
where $\eta$ is a real parameter in $[0,1]$ and $\omega=e^{2\pi \mathrm{i}/4}$ is the fourth root of unity. To construct a unitary matrix realizing $H$, we follow the same procedure as in Ref.~\cite{bosonbunching}. Comparing $H=M^{\dagger}M$ with Eq.~\eqref{eq:def_of_H}, it is sufficient to construct a $5\times 5$ unitary matrix $U$ whose rows indexed by the output modes in $\kappa$ coincide with the two rows of $M$. Since these rows are orthonormal, they can in principle be completed into an orthonormal basis, for instance using the Gram--Schmidt algorithm. In the present case, however, an explicit completion follows directly from the structure of $M$. The last four entries of its first row are proportional to the first row of a four-mode discrete Fourier transform, while those of its second row are equal to the second row of the same Fourier transform. We can therefore choose
\begin{equation}
\renewcommand{\arraystretch}{1.53}
U=
\begin{pmatrix}
-\sqrt{\eta} & \frac{\sqrt{1-\eta}}{2} & \frac{\sqrt{1-\eta}}{2} & \frac{\sqrt{1-\eta}}{2} & \frac{\sqrt{1-\eta}}{2}\\ 
\sqrt{1-\eta} & \frac{\sqrt{\eta}}{2} & \frac{\sqrt{\eta}}{2} & \frac{\sqrt{\eta}}{2} & \frac{\sqrt{\eta}}{2} \\
0 & \frac{1}{2} & \frac{\omega}{2} & \frac{\omega^{2}}{2} & \frac{\omega^{3}}{2}\\
0 & \frac{1}{2} & \frac{\omega^{2}}{2} & \frac{\omega^{4}}{2} & \frac{\omega^{6}}{2}\\
0 & \frac{1}{2} & \frac{\omega^{3}}{2} & \frac{\omega^{6}}{2} & \frac{\omega^{9}}{2}
\end{pmatrix},
\end{equation}
so that the second and third rows of $U$ correspond to the two rows of $M$. Labeling the five spatial modes as $A,0,1,2,3$, where $A$ stands for ``auxiliary'', the second and third rows of $U$ correspond to the output modes $0$ and $1$, hence the relevant bunching subset is $\kappa=\{0,1\}$. With this labeling, the unitary can be implemented by applying a four-mode Fourier interferometer to modes $0,1,2,3$, followed by a beam splitter of transmittance~$\eta$ that is coupling the auxiliary mode $A$ to the output mode~$0$ of the Fourier interferometer, as shown in Fig.~\ref{fig:Counterexample_Interferometer}.

Let us turn to the 5-photon entangled input state that realizes this adapted counterexample from Ref.~\cite{Tran_2022}. Following Sec.~\ref{sec:refomulation_POT}, it is given by $\bm{v}_{\max}$, that is, the normalized eigenvector of $\mathscr{C}^{\bm{r}^{*}}(H)$ associated with its largest eigenvalue, with the internal occupation vector $\bm{r}^*=(3,2)$. Since $\bm{r}^*$ is two-dimensional, the corresponding internal states can be encoded in polarization. The matrix $\mathscr{C}^{\bm{r}^*}(H)$ has dimension $d_{\bm{r}^*}=5!/(3!\, 2!)= 10$, so that the corresponding input state only contains ten terms in the superposition, instead of $5! = 120$ terms as required by the construction of Ref.~\cite{shchesnovich2016universality}. We associate the first component of $\bm{r}^*$ with horizontal polarization and the second with vertical polarization. The entangled input state is thus some superposition of the ten possible assignments of three horizontally polarized photons and two vertically polarized photons among the five spatial input modes $A,0,1,2,3$. The amplitudes of these ten configurations in the superposition are contained in $\bm{v}_{\max}$. In other words, each configuration (i.e., the index of each entry of $\bm{v}_{\max}$) is associated to an ordered bipartition of the set $\{A,0,1,2,3\}$ into a subset of size 3 and a subset of size 2. We use the lexicographic order over bipartitions to express the components of the eigenvector as
\begin{align}
\label{eq:v_max}
\begin{aligned}
\bm{v}_{\max}
=
&\frac{1}{\sqrt{42}}
\begin{pmatrix}
3 &
\omega^{1} &
3\omega^{2} &
3\omega^{2} &
\omega^{3} &
3 &
\omega^{3} &
\omega^{1} &
\omega^{3} &
\omega^{1}
\end{pmatrix}^{T}\!\!\!,
\end{aligned}
\end{align}
where $\omega=e^{2\pi\mathrm{i}/4}$. 
To illustrate how the entangled input state is constructed from $\bm{v}_{\max}$, let us consider its first component, namely $3/\sqrt{42}$, which is associated with bipartition $(\{A,0,1\},\{2,3\})$. This corresponds to three horizontally polarized photons entering modes $A$, $0$, and $1$, and two vertically polarized photons entering modes $2$ and $3$, yielding the term
\begin{equation}
\label{eq:example_state}
    \frac{3}{\sqrt{42}}\hat{a}^{\dagger}_{AH}\hat{a}^{\dagger}_{0H}\hat{a}^{\dagger}_{1H}\hat{a}^{\dagger}_{2V}\hat{a}^{\dagger}_{3V}\ket{0}.
\end{equation}
Applying the same procedure to all components of $\bm{v}_{\max}$ gives the five-photon entangled state that maximizes the bunching probability (in subsection \ref{sec:fives_photons}, below, we analyze the structure of this state in more details).

Note here that $\bm{v}_{\max}$, as well as the enhancement ratio
\begin{equation}
\label{eq:ratio_num}
R=\frac{\lambda_{\max}\left(\mathscr{C}^{\bm{r}^{*}}(H)\right)}{\perm{H}},
\end{equation}
depend on $\eta$. The vector $\bm{v}_{\max}$ displayed in Eq. \eqref{eq:v_max} was obtained by maximizing the ratio~\eqref{eq:ratio_num} over $\eta$, which leads to\footnote{The corresponding maximum is $R^{*}=7/(3\sqrt{5})\approx1.0435$. As we shall see below, there exists another local maximum of $R$ for another value of $\eta$, giving another vector $\bm{v}$, see cyan curve in Fig.~\ref{fig:severals_eta} (corresponding to $n=5$ photons).} $\eta=5^{-1/4}\approx 0.67$. This choice fixes both the input state and the transmittance of the beam splitter.

Before further analyzing the entangled state that exhibits enhanced bunching and investigating the underlying mechanism, we first consider the state of fully indistinguishable bosons, which serves as a benchmark. While the corresponding bunching probability in $\kappa$ can be obtained directly as $\perm{H}$, following how the state propagates through the interferometer reveals how its different components contribute to the bunching probability and provides the basis for understanding how entanglement can enhance such a probability.

\subsection{Five indistinguishable photons}
\label{sec:5_indist_photons}
The input state of the five indistinguishable photons is
\begin{align}
\ket{\Psi_{ind}^{\mathrm{in}}}=\hat{a}_{A}^\dagger \hat{a}_{0}^\dagger \hat{a}_{1}^\dagger \hat{a}_{2}^\dagger \hat{a}_{3}^\dagger\ket{0}.
\end{align}
This state is invariant under the cyclic permutation operator, corresponding to $l=0$ in the suppression law introduced in Section~\ref{sec:Suppression_laws}. Hence, only output configurations satisfying $f(\bm{s})=0$ are allowed. When restricting to configurations supported exclusively on modes $0$ and $1$, this condition allows only configurations such that all four photons occupy mode $0$ or all four occupy mode $1$. The corresponding component is therefore a subnormalized NOON state~\cite{Pryde_2003},

\begin{align}
\ket{\Psi_{ind}^{\mathrm{F}}}=
\frac{1}{16}
\hat{a}_{A}^\dagger
\left(
\hat{a}_{0}^{\dagger\,4}
-
\hat{a}_{1}^{\dagger\,4}
\right)
\ket{0}.
\end{align}
After the Fourier interferometer, the probability that all the photons are in modes $A$, $0$, and $1$ is
\begin{equation}
P^{\mathrm{F}}_{ind}=
\braket{\Psi_{ind}^{\mathrm{F}}}
{\Psi_{ind}^{\mathrm{F}}}=
\frac{3}{16}.
\end{equation}
The subsequent beam splitter mixes modes $A$ and $0$. We use the convention
\begin{align}
\label{eq:conv_beam_splitter}
\hat{a}_{A}^{\dagger}
&\rightarrow
-\sqrt{\eta}\,\hat{a}_{A}^{\dagger}
+
\sqrt{1-\eta}\,\hat{a}_{0}^{\dagger},
\\
\hat{a}_{0}^{\dagger}
&\rightarrow
\sqrt{1-\eta}\, \hat{a}_{A}^{\dagger}
+\sqrt{\eta}\, \hat{a}_{0}^{\dagger}.
\end{align}
Keeping only the component where all five photons are detected inside $\kappa$ yields
\begin{align}
\ket{\Psi_{ind}^{\kappa}}=
\frac{\sqrt{1-\eta}}{16}
\left(
\eta^2 \hat{a}_{0}^{\dagger\,5}
-
\hat{a}_{0}^{\dagger}\hat{a}_{1}^{\dagger\,4}
\right)
\ket{0}.
\end{align}
By taking the squared norm of $\ket{\Psi_{ind}^{\kappa}}$, the corresponding bunching probability is 
\begin{equation}
\label{eq:Proba_5_photon_indist}
P^{\kappa}_{ind}
=
\frac{3(1-\eta)}{32}
\left(
5\eta^4+1
\right).
\end{equation}

This expression highlights the role of the beam splitter. The component $\hat{a}_{0}^{\dagger\,5}$, which is expected to be the dominant bosonic factor, is strongly attenuated by the beam splitter transmittance since the four photons in mode $0$ must all exit without populating output mode $A$. This produces the additional factor $\eta^4$ in the probability. By contrast, the component $\hat{a}_{1}^{\dagger\,4}$ is not attenuated by the beam splitter. [Both components are equally affected by the photon initially occupying mode $A$ which cannot stay in output mode $A$; this gives the common factor $(1-\eta)$.] Thus, depending on the value of $\eta$, the beam splitter can substantially reduce the bunching probability for fully indistinguishable photons.

\subsection{Five entangled photons}
\label{sec:fives_photons}

Let us analyze the structure of the five-photon entangled input state corresponding to the eigenvector $\bm{v}_{\max}$ of Eq. \eqref{eq:v_max}, whose components are indexed by the ten possible polarization configurations. We may group the terms into three normalized states, leading to the compact form 
\begin{equation}
\label{eq:input_stat_5_photons}
    \ket{\Psi_{ent}^{\mathrm{in}}}=\alpha\ket{a}+\beta_1\ket{b_1}+\beta_2\ket{b_2},
\end{equation}
where $\alpha=\mathrm{i}\sqrt{2/21}$, $\beta_1=\sqrt{6/7}$ and $\beta_2=-\mathrm{i}\sqrt{1/21}$. The states $\ket{a}$, $\ket{b_1}$, and $\ket{b_2}$ are the following three normalized states:
\begin{align}
    \ket{a}&=\frac{1}{2}\hat{a}^{\dagger}_{AV}
    \sum_{i=0}^{3}\omega^{2i}\,
    \hat{a}^{\dagger}_{iV}\prod_{j\neq i}\hat{a}^{\dagger}_{jH}\ket{0},\\
\ket{b_1}&=
\frac{1}{2}\,\hat{a}^\dagger_{AH}\sum_{i=0}^{3}
\omega^{2i}\,\hat{a}^\dagger_{iV}\hat{a}^\dagger_{(i+1)V}\prod_{j\notin\{i,i+1\}}\hat{a}^\dagger_{jH}\ket{0},\\
\ket{b_2}&=
\frac{1}{\sqrt{2}}\,\hat{a}^\dagger_{AH}
\sum_{i=0}^{1}
\omega^{2i}\,
\hat{a}^\dagger_{iV}
\hat{a}^\dagger_{(i+2)V}
\prod_{j\notin\{i,i+2\}}\hat{a}^\dagger_{jH}\ket{0}.
\end{align}
Here, the mode indices are understood modulo four. Interestingly, each of the states $\ket{a}$, $\ket{b_1}$, and $\ket{b_2}$ is an eigenstate of the cyclic-shift operator satisfying $\hat{C}\ket{\psi}=\omega^{-2}\ket{\psi}$. The resulting suppression law (see Section~\ref{sec:Suppression_laws}) therefore restricts the output of the Fourier interferometer to configurations satisfying $f(\bm{s})=2 ~(\mathrm{mod}~ 4)$. When considering only configurations supported on modes $0$ and $1$, this condition requires two photons to occupy each of these two spatial output modes of the Fourier interferometer, whereas any other configuration is forbidden. Specifically, propagating these three states through the Fourier interferometer, followed by postselecting on all photons occupying the modes $\{A,0,1\}$, results in the following states: 
\begin{align}
\ket{a^{\mathrm{F}}}&=
\frac{1}{8} \hat{a}^\dagger_{AV}\left( \hat{a}^\dagger_{1H}\hat{a}^\dagger_{0V} - \hat{a}^\dagger_{0H}\hat{a}^\dagger_{1V} \right)\,\hat{a}^\dagger_{0H}\hat{a}^\dagger_{1H}\ket{0},\\
\ket{b_1^{\mathrm{F}}}&=
\frac{\mathrm{i}}{8} \hat{a}^\dagger_{AH}\left( \hat{a}^\dagger_{1H}\hat{a}^\dagger_{0V} - \hat{a}^\dagger_{0H}\hat{a}^\dagger_{1V} \right)^2\ket{0},\\
\ket{b_2^{\mathrm{F}}}&=
\frac{1}{8\sqrt{2}}\hat{a}^{\dagger}_{AH} \left( \hat{a}^\dagger_{1H}\hat{a}^\dagger_{0V} - \hat{a}^\dagger_{0H}\hat{a}^\dagger_{1V} \right)\nonumber\\
&~~~~~~~~~~~~~~~~~~~~\times\left( \hat{a}^\dagger_{1H}\hat{a}^\dagger_{0V} + \hat{a}^\dagger_{0H}\hat{a}^\dagger_{1V} \right)\ket{0}.
\end{align}
Hence, the projected state after the Fourier interferometer is therefore
$\ket{\Psi_{ent}^{\mathrm{F}}} = \alpha\ket{a^{\mathrm{F}}}+\beta_1\ket{b^{\mathrm{F}}_1}+\beta_2\ket{b^{\mathrm{F}}_2}$.
Its squared norm gives the probability $P^{\mathrm{F}}_{ent}=19/112$ that all photons occupy the modes $\{A, 0, 1\}$. Comparing to its counterpart for the input state of indistinguishable photons, we obtain a ratio $R^{\mathrm{F}}=19/21\approx0.905$. Although this ratio is close to $1$, the Fourier interferometer alone does not give rise to entanglement-enhanced bunching; the beam splitter is therefore necessary for the entangled state to exceed the benchmark of indistinguishable photons.

The action of the beam splitter yields the following projected components on subset $\kappa=\{0,1\}$:
\begin{align}
\ket{a^{\kappa}}&=
\frac{\sqrt{\eta^2(1-\eta)}}{8} \left( \hat{a}^\dagger_{1H}\hat{a}^\dagger_{0V} - \hat{a}^\dagger_{0H}\hat{a}^\dagger_{1V} \right)\nonumber\\
&~~~~~~~~~~~~~~~~~~~~~~~~~~~~~~~~~~~\times\,\hat{a}^\dagger_{0V}\hat{a}^\dagger_{0H}\hat{a}^\dagger_{1H}\ket{0},\\
\ket{b_1^{\kappa}}&=
\frac{\mathrm{i}\sqrt{\eta^2(1-\eta)}}{8} \hat{a}^\dagger_{0H}\left( \hat{a}^\dagger_{1H}\hat{a}^\dagger_{0V} - \hat{a}^\dagger_{0H}\hat{a}^\dagger_{1V} \right)^2\ket{0},\\
\ket{b_2^{\kappa}}&=
\frac{\sqrt{\eta^2(1-\eta)}}{8\sqrt{2}}\hat{a}^{\dagger}_{0H} \left( \hat{a}^\dagger_{1H}\hat{a}^\dagger_{0V} - \hat{a}^\dagger_{0H}\hat{a}^\dagger_{1V} \right)\nonumber\\
&~~~~~~~~~~~~~~~~~~~~~~~~\times\left( \hat{a}^\dagger_{1H}\hat{a}^\dagger_{0V} + \hat{a}^\dagger_{0H}\hat{a}^\dagger_{1V} \right)\ket{0}.
\end{align}
Combining these three contributions and replacing $\alpha, \beta_1, \beta_2$ by their previously determined values gives our final expression of the entangled input state
\begin{align}
\ket{\Psi^{\kappa}_{ent}}&=\alpha\ket{a^{\kappa}}+\beta_1\ket{b^{\kappa}_1}+\beta_2\ket{b^{\kappa}_2}
\nonumber\\
&= \frac{1}{8}\sqrt{\frac{7}{6}}\,\sqrt{\eta^2(1-\eta)}\,
\hat{a}^\dagger_{0H}
\left(
\hat{a}^{\dagger}_{0H}\hat{a}^{\dagger}_{1V}
- \hat{a}^{\dagger}_{1H}\hat{a}^{\dagger}_{0V}
\right)^2\ket{0}.
\end{align}
The factor $\sqrt{2}$ between $\alpha$ and $\beta_2$ compensates the factor $1/\sqrt{2}$ acquired by $\ket{b_2^{\kappa}}$ through the Fourier interferometer. Consequently, the contributions from $\ket{a^{\kappa}}$ and $\ket{b_2^{\kappa}}$ combine into a component proportional to $\ket{b_1^{\kappa}}$. The resulting state $\ket{\Psi^{\kappa}_{ent}}$ is therefore proportional to $\ket{b_1^{\kappa}}$. Taking its squared norm gives the bunching probability
\begin{equation}
\label{eq:Proba_5_photon_entangled}
    P^{\kappa}_{ent}=\frac{7}{16} \eta^2(1 - \eta).
\end{equation}
Using Eq.~\eqref{eq:Proba_5_photon_indist}, this yields the enhancement ratio
\begin{equation}
    R_5=\frac{14}{3}\frac{\eta^2}{5\eta^4+1}.
\end{equation}
Maximizing this ratio gives $\eta_5^{*}=(1/5)^{1/4}$, consistently with the value introduced above, and yields
\begin{equation}
R_5^{*}=\frac{7}{3\sqrt{5}}\approx1.0435,
\end{equation}
exceeding the value $R\approx1.0168$ reported in Ref.~\cite{shchesnovich2016permanent}.

\subsection{Mechanism for entanglement-enhanced bunching}
\label{sec:Mechanism_ent_enh}
The mechanism behind this enhancement can be understood as the combination of two effects. First, the suppression law of the four-mode Fourier interferometer leads to very distinct output patterns for the entangled input states in comparison with the state of fully indistinguishable photons. Under a cyclic shift, the entangled state acquires a phase $\omega^{-2}$, whereas the indistinguishable state remains invariant. Consequently, the entangled state gives rise to components with two photons in mode $0$ and two photons in mode $1$. In contrast, for indistinguishable photons, the state after the Fourier interferometer and postselection is a NOON state, in which all four photons occupy either mode $0$ or mode $1$. 
The second effect behind the enhancement originates from the beam splitter, which effects a stronger attenuation on the NOON state than on the output state associated with an entangled input, hence it further penalizes the bunching probability for fully indistinguishable photons. The component of the NOON state with four photons in mode $0$ leads to an output configuration with all five photons occupying mode 0, which benefits from a bosonic enhancement factor of 5 compared with the configuration where four photons occupy mode $1$ and the auxiliary photon occupies mode $0$. However, this expected dominant contribution happens to be the most strongly attenuated one by the beam splitter. This is because, for all five photons to exit within $\kappa$, the four photons initially occupying mode $0$ must remain in this mode, while the auxiliary photon must enter it, resulting in a probability factor $(1-\eta)\eta^4$. Note that the other component of the NOON state only requires the ancillary photon to enter mode $0$ and therefore acquires a factor $(1-\eta)$, which overall explains Eq.~\eqref{eq:Proba_5_photon_indist}. By contrast, for the entangled input state, only two photons need to remain in mode $0$, so all relevant components acquire the factor $\eta^2(1-\eta)$, in accordance with Eq.~\eqref{eq:Proba_5_photon_entangled}. The beam splitter thus suppresses to a greater extent the contribution of fully indistinguishable photons, which would otherwise dominate the bunching probability in view of the bosonic statistics, allowing the entangled state to outperform the case of indistinguishable photons.

The first effect, related to the Fourier suppression laws, explains the choice of the symmetries for the states $\ket{a}$, $\ket{b_1}$, and $\ket{b_2}$, but not the specific values of the coefficients $\alpha$, $\beta_1$, and $\beta_2$. The second effect arises from the coherent combination of the three contributions within $\kappa$. In particular, the relative amplitude and phase between $\alpha$ and $\beta_2$ are chosen such that the contributions from $\ket{a^{\kappa}}$ and $\ket{b_2^{\kappa}}$ combine into a component proportional to $\ket{b_1^{\kappa}}$. The three contributions therefore add coherently, yielding a single final term proportional to
$
\hat{a}^\dagger_{0H}
\left(
\hat{a}^{\dagger}_{0H}\hat{a}^{\dagger}_{1V}
- \hat{a}^{\dagger}_{1H}\hat{a}^{\dagger}_{0V}
\right)^2\ket{0}
$.
Choosing $\ket{b_1}$ alone as the input state would also yield a projected state proportional to this same final state, but with a smaller probability of reaching the relevant output sector after the beam splitter. The superposition defined by $\alpha$, $\beta_1$, and $\beta_2$ therefore preserves the final-state structure while increasing the corresponding transition probability, with the chosen coefficients maximizing the resulting bunching probability.

\section{Entanglement-enhanced bunching with arbitrary photon number}
\label{sec:Scaling and mechanism}

The five-photon construction based on an adapted version of the counterexample of Ref.~\cite{Tran_2022}, presented in the previous section, corresponds to a four-mode Fourier interferometer supplemented with one auxiliary input mode. We now consider a natural generalization of this interferometric circuit, using a $q$-mode Fourier interferometer acting on modes $0,\ldots,q-1$, while an auxiliary mode $A$ is coupled to the output mode $0$ by a beam splitter of transmittance $\eta$. The total number of photons is $n=q+1$, and the previous five-photon setup is recovered as a special case for $q=4$. We first extend to this family of interferometers the calculation of bunching probability for fully indistinguishable photons as derived in Section~\ref{sec:5_indist_photons}.

\subsection{Indistinguishable photons}

As a benchmark, let us consider $(q+1)$ fully indistinguishable photons in state
\begin{align}
\ket{\Psi_{ind}^{\mathrm{in}}}
=
\hat{a}_A^\dagger
\prod_{i=0}^{q-1}\hat{a}_i^\dagger
\ket{0}.
\end{align}
As in the five-photon case, only the component in which the photons exiting the Fourier interferometer occupy modes $0$ and $1$ can contribute to the bunching events in $\kappa=\{0,1\}$. Due to the suppression law of the $q$-mode Fourier interferometer, this projected component is a subnormalized NOON state,
\begin{align}
\label{eq:noon_any_q}
\ket{\Psi_{ind}^{\mathrm{F}}}
=
\frac{1}{q^{q/2}}
\hat{a}_A^\dagger
\left(
\hat{a}_0^{\dagger\, q}
-
(-1)^q\hat{a}_1^{\dagger\, q}
\right)
\ket{0}.
\end{align}
The probability that all photons occupy the modes $A,0,1$ after the Fourier interferometer is therefore
\begin{equation}
P^{\mathrm{F}}_{ind}
=
\frac{2q!}{q^q}.
\end{equation}
By keeping only the component where all $(q+1)$ photons are detected in $\kappa=\{0,1\}$, we obtain
\begin{align}
\ket{\Psi_{ind}^{\kappa}}
=
\sqrt{\frac{(1-\eta)}{q^{q}}}
\left(
\eta^{q/2}\hat{a}_0^{\dagger\,(q+1)}
-
(-1)^q \hat{a}_0^\dagger \hat{a}_1^{\dagger q}
\right)
\ket{0}.
\end{align}
Here, it is important to note the exponentially decreasing factor affecting the first component of the state. Taking the squared norm gives the two-mode bunching probability for indistinguishable photons
\begin{equation}
\label{eq:indist_bunching_general_q}
P^{\kappa}_{ind}
=
\frac{(1-\eta)q!}{q^q}
\left(
(q+1)\eta^q+1
\right).
\end{equation}
For $q=4$, this expression reduces to Eq.~\eqref{eq:Proba_5_photon_indist}. Similarly to the five-photon case, for $\eta<1$ and sufficiently large $q$, the beam splitter strongly suppresses (with a factor $\eta^q$) the contribution of the first term. This factor counterbalances the expected enhancement of this term due to the bosonic factor $(q+1)$, corresponding to the bunching of $q$ photons with the additional auxiliary photon into the output mode 0 of the beam splitter.

\subsection{Entangled photons}
\label{sec:Entangled_particles_scaling}

\begin{figure}[t]
    \centering
    \includegraphics[width = 0.5
    \textwidth]{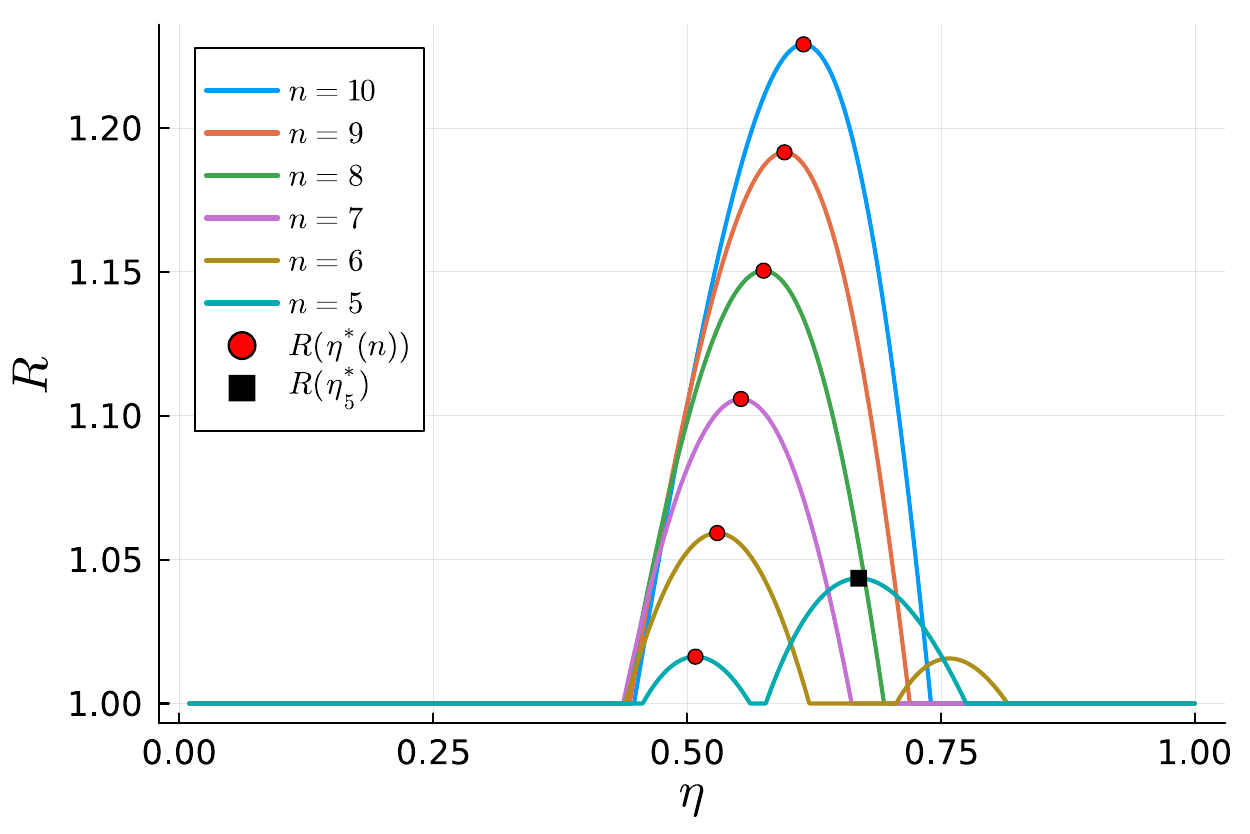}
\caption{\justifying
Enhancement ratio as a function of the beam splitter transmittance $\eta$ for several total photon numbers $n=q+1$. The solid curves show the numerical ratio
$R^{\mathrm{num}}(H(\eta))=\lambda_{\max}\left(\mathscr{C}^{\bm{r}^{*}}(H(\eta))\right)/\perm{H(\eta)}$.
The red dots indicate the analytical values derived in Eq.~\eqref{eq:best_Rq}, evaluated at $\eta^{*}(q)=(q^2-1)^{-1/q}$. The black square indicates the value obtained at the optimized five-photon transmittance $\eta_5^{*}=5^{-1/4}$. For five photons, $\eta_5^{*}$ yields a larger ratio than $\eta^{*}(q)$, whereas, for all tested photon numbers $n\geq 6$, the maximum is attained at $\eta^{*}(q)$.
}
\label{fig:severals_eta}
\end{figure}

Remember that the entangled input state that maximizes the bunching probability in subset $\kappa$ depends on the beam splitter transmittance $\eta$.
Since analytically deriving the leading eigenvector of $\mathscr{C}^{\bm{r}^{*}}(H)$ is not straightforward, we adopt a constructive approach guided by numerical results for small photon numbers to identify a family of entangled input states that can be generalized to arbitrary photon numbers. Since the leading eigenvector is $\eta$-dependent, we numerically evaluate the ratio \begin{equation}
    \frac{\lambda_{\max}\left(\mathscr{C}^{\bm{r}^{*}}(H(\eta))\right)}
{\perm{H(\eta)}}
\end{equation}
as a function of $\eta$, taking $\bm{r}^{*}=(n-2,2)$ for several values of the photon number $n$. The corresponding curves are plotted in Fig.~\ref{fig:severals_eta}. These results indicate that, for six photons or more, a direct generalization of the five-photon state of Eq.~\eqref{eq:input_stat_5_photons} no longer yields the maximum enhancement ratio (or does not even lead to an enhancement)\footnote{In Fig.~\ref{fig:severals_eta}, the direct generalization of Eq.~\eqref{eq:input_stat_5_photons} for $n=6$ (brown curve) leads to a local maximum on the right, which is lower than the global maximum associated with the new input state of Eq.~\eqref{eq:entangled_input_sate_any_q}. For $n=7$ (purple curve) and beyond, there is simply no maximum with the generalization of Eq.~\eqref{eq:input_stat_5_photons}, while we clearly see another family of maxima (red circles) for the input states of Eq.~\eqref{eq:entangled_input_sate_any_q}. It so happens that $n=5$ is a singular case, where Eq.~\eqref{eq:input_stat_5_photons} gives the maximum instead of Eq.~\eqref{eq:entangled_input_sate_any_q}.}. However, the numerical optimization also reveals a different family of entangled states that achieves a larger ratio for higher photon numbers. Following the same construction procedure as in Section~\ref{sec:fives_photons}, this family of  $(q+1)$-photon input states can be written as
\begin{equation}
\label{eq:entangled_input_sate_any_q}
\ket{\Psi_{ent}^{\mathrm{in}}}
=
\alpha\ket{a}
+
\sum_{k=1}^{\lfloor \frac{q-1}{2} \rfloor}
\beta_k\ket{b_k},
\end{equation}
where $\lfloor \cdot \rfloor$ denotes the floor function. Since the coefficients $\alpha$ and $\beta_k$ depend on the photon number, the numerical results alone are insufficient to determine their general form for an arbitrary number of photons. We will therefore derive these coefficients analytically by maximizing the bunching probability of $\ket{\Psi_{ent}^{\mathrm{in}}}$ in $\kappa$. The normalized states $\ket{a}$ and $\ket{b_k}$ are defined as
\begin{align}
\ket{a}
&=
\frac{1}{\sqrt{q}}\,
\hat{a}^{\dagger}_{AV}
\sum_{i=0}^{q-1}
\omega^i\,
\hat{a}_{iV}^\dagger
\prod_{j \neq i}
\hat{a}_{jH}^\dagger
\ket{0},\label{eq:a_states}
\\
\ket{b_k}
&=
\frac{1}{\sqrt{q}}\,
\hat{a}^{\dagger}_{AH}
\sum_{i=0}^{q-1}
\omega^i\,
\hat{a}_{iV}^\dagger
\hat{a}_{(i+k)V}^\dagger
\!\!\!\prod_{j\notin\{i,i+k\}}
\hat{a}_{jH}^\dagger \label{eq:bk_states}
\ket{0},
\end{align}
where $\omega=e^{2\pi \mathrm{i}/q}$. Since $\bm{r}^{*}=(n-2,2)$, the sum only involves configurations containing exactly two vertically polarized photons. In $\ket{a}$, one vertically polarized photon is injected into the auxiliary mode $A$, which subsequently enters the beam splitter. In contrast, in the states $\ket{b_k}$, both vertically polarized photons enter the Fourier interferometer. The index $k$ labels the separation (in terms of spatial mode index) between these two vertically polarized photons in the input modes. As before, all mode indices are understood modulo $q$.

A key difference with respect to the state in Eq.~\eqref{eq:input_stat_5_photons} is that the entangled states $\ket{a}$ and $\ket{b_k}$ are eigenstates of the cyclic shift operator corresponding to another eigenvalue
\begin{equation}
\hat{C}\ket{a}=\omega^{-1}\ket{a},
\qquad
\hat{C}\ket{b_k}=\omega^{-1}\ket{b_k},
\quad \forall k,q.
\end{equation}
The resulting suppression law, as explained in Section~\ref{sec:Suppression_laws}, therefore restricts the output of the Fourier interferometer to configurations satisfying $f(\bm{s})=q-1$ $(\mathrm{mod}~ q)$. When considering only configurations supported on modes $0$ and $1$, this condition imposes $\bm{s}=(1,q-1,0,\ldots,0)$, corresponding to one photon in mode $0$ and the remaining $q-1$ photons in mode $1$. This ensures that $q-1$ photons bunch in $\kappa$ without needing to pass through the beam splitter. In contrast, a direct generalization of the five-photon construction of Section~\ref{sec:Anomalous_bunching_with_5_particles} to higher number of photons would lead to the allowed photon-counting patterns contributing to the multimode bunching probability to be of the form $\bm{s}=(2,q-2,0,\ldots,0)$. 

In Appendix~\ref{app:through_fourier} we show that, after the Fourier interferometer and postselection on observing all photons in the modes $\{A,0,1\}$, the states $\ket{a}$ and $\ket{b_k}$  are transformed into the following subnormalized states
\begin{align}
\label{eq:a^F_q}
\ket{a^{\mathrm{F}}}&=\sqrt{\frac{1}{q^{(q-1)}}}\, 
\hat{a}^\dagger_{AV}  \hat{a}^{\dagger\,(q-2)}_{1H} \Big(\hat{a}^\dagger_{0V}\hat{a}^\dagger_{1H}  
- \hat{a}^\dagger_{0H}   \hat{a}^\dagger_{1V} \Big)\ket{0},\\
   \ket{b^{\mathrm{F}}_k}&=\sqrt{\frac{1}{{q^{(q-1)}}}}
    2\cos\left(\frac{k\pi}{q}\right)e^{-\mathrm{i}\pi\frac{k}{q}}
    \hat{a}^\dagger_{AH}\, \hat{a}^\dagger_{1V}\, \hat{a}^{\dagger\,(q-3)}_{1H}\nonumber\\ 
&~~~~~~~~~~~~~~~~~~~~~~~~~~\times\left(
\hat{a}^\dagger_{0V}\,\hat{a}^\dagger_{1H}
-
\hat{a}^\dagger_{0H}\,\hat{a}^\dagger_{1V}
\right) \ket{0},\label{eq:b^F_q}
\end{align}
so that the total subnormalized state occupying modes $\{A,0,1\}$ is
\begin{equation}
\ket{\Psi_{ent}^{\mathrm{F}}} = \alpha\ket{a^{\mathrm{F}}}+\sum_{k=1}^{\lfloor (q-1)/2 \rfloor}\beta_k\ket{b^\mathrm{F}_k}.
\end{equation}
It is interesting to remark that, even though the states $\ket{b_k}$ are orthogonal to each other, after the propagation through the Fourier interferometer and postselection, the generated states $\ket{b^{\mathrm{F}}_k}$ all contribute to the same output component, $\hat{a}^\dagger_{AH}\, \hat{a}^\dagger_{1V}\, \hat{a}^{\dagger\,(q-3)}_{1H} 
\left(
\hat{a}^\dagger_{0V}\,\hat{a}^\dagger_{1H}
-
\hat{a}^\dagger_{0H}\,\hat{a}^\dagger_{1V}\right)$. 
Hence, the coefficients $\beta_k$ can already be partially fixed to maximize the constructive interference among the states $\ket{b^{\mathrm{F}}_k}$. This requires choosing their phases so that these contributions add coherently. For this, we need to  compensate the phase $e^{-\mathrm{i}\pi k/q}$ acquired through the Fourier interferometer and thus fix the phase of $\beta_k$ to be $e^{\mathrm{i}\pi k/q}$. It remains to determine the moduli of the coefficients $\beta_k$. Owing to the normalization of $\ket{\Psi^{\mathrm{in}}_{ent}}$, they satisfy
\begin{equation}
\sum_k|\beta_k|^2=1-|\alpha|^2.
\end{equation}
The factor $\cos(k\pi/q)$ in Eq.~\eqref{eq:b^F_q} implies that smaller values of $k$ correspond to larger transition amplitudes for $\ket{b_k^F}$. A natural first guess would therefore be to concentrate all the available weight on $k=1$, by choosing $|\beta_1|^2=1-|\alpha|^2$ and $|\beta_k|^2=0$ for all $k>1$. However, as shown in Appendix~\ref{app:select_coef}, this choice is not optimal. The bunching probability is instead maximized for
\begin{equation} \beta_k = 2\sqrt{\frac{(1-|\alpha|^2)}{q-2}}\cos\left(\frac{k\pi }{q}\right)e^{\mathrm{i}\pi k/q}.\end{equation}
With this choice of coefficients, the state after the Fourier interferometer becomes
\begin{widetext}
\begin{align} 
\ket{\Psi^{\mathrm{F}}_{ent}}
=
\frac{1}{\sqrt{q^{q-1}}}\hat{a}^{\dagger\,(q-3)}_{1H}
\left(
\alpha\,\hat{a}^\dagger_{AV}\,
\hat{a}^{\dagger}_{1H}
+
\sqrt{(q-2)(1-|\alpha|^2)}\,
\hat{a}^\dagger_{AH}\,
\hat{a}^\dagger_{1V}
\right)
\left(
\hat{a}^\dagger_{0V}\,\hat{a}^\dagger_{1H}
-
\hat{a}^\dagger_{0H}\,\hat{a}^\dagger_{1V}
\right)
\ket{0}.
\end{align}
\end{widetext}
Its norm gives
$P^{\mathrm{F}}_{ent}=\frac{(q-2)!}{q^{q-2}}$.
Since this quantity is independent of $\alpha$, we leave $\alpha$ unspecified at this stage and determine it later by maximizing the bunching probability after the beam splitter. The ratio with respect to the fully indistinguishable case is $R_q^{\mathrm{F}}=\frac{q}{2(q-1)}$, which remains smaller than one for all $q$ and approaches $1/2$ in the large-$q$ limit.

\begin{figure}[t]
    \centering
    \includegraphics[width = 0.5\textwidth]{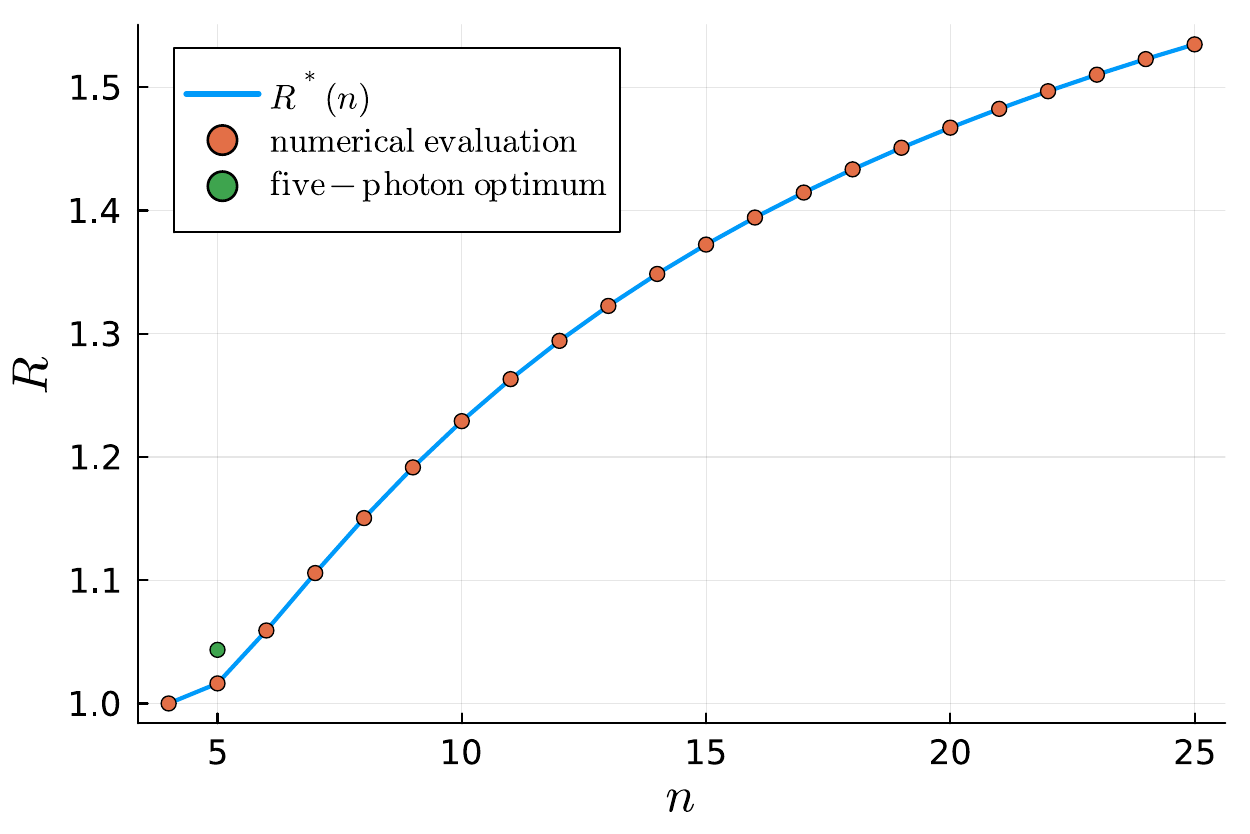}
    \caption{\justifying 
Enhancement ratio as a function of the total number of photons $n=q+1$, where $q$ is the number of photons entering the Fourier interferometer. The blue curve shows the analytical expression $R^{*}(n)$ obtained from Eq.~\eqref{eq:best_Rq} for the explicit entangled input state constructed in Section~\ref{sec:Scaling and mechanism}, with the beam splitter transmittance set to $\eta^{*}(q)=(q^2-1)^{-1/q}$. The orange dots show the corresponding numerical evaluation $\lambda_{\max}(\mathscr{C}^{\bm{r}}(H))/\perm{H}$, obtained by diagonalizing the Pate matrix associated with the same interferometer. The agreement between the analytical curve and the numerical values shows that, for the selected beam splitter transmittance, the constructed input state attains the maximal ratio for the tested values of $n$. Since the ratio is already larger than one for $n=5$, this construction exhibits enhanced bunching starting from five photons. The green dot indicates the optimum of the five-photon construction, evaluated at its own optimal transmittance $\eta=5^{-1/4}$.
} 
\label{fig:violation ratio_scaling_contstant}
\end{figure}

After the Fourier interferometer, the photons in modes $A$ and $0$ enter a beam splitter. To maximize the bunching probability at this stage, the reduced two-photon state obtained by tracing out all spatial modes except $A$ and $0$ should be supported entirely on the symmetric subspace of the internal states, as in the example given in Eq.~\eqref{eq:state_inv}. Indeed, once the problem is restricted to these two modes, bunching within $\kappa$ effectively reduces to a single-mode bunching problem and is therefore maximized by such a state. According to Appendix~\ref{app:select_alpha}, this imposes $\sqrt{(q-2)(1-|\alpha|^2)}=-\alpha $, giving $\alpha=-\sqrt{\frac{q-2}{q-1}}$, 
which fully determines all the coefficients appearing in Eq.~\eqref{eq:entangled_input_sate_any_q}.
The component projected onto $\kappa$ is then
\begin{align} 
&\ket{\Psi_{ent}^\kappa}   \nonumber
\\&=
\sqrt{\frac{q-2}{q-1}
\frac{\eta(1-\eta)}{q^{(q-1)}}}
\,\hat{a}^{\dagger\,(q-3)}_{1H}
\bigl(
\hat{a}^\dagger_{0H}\hat{a}^\dagger_{1V}
-
\hat{a}^\dagger_{1H}\hat{a}^\dagger_{0V}
\bigr)^2
\ket{0}.
\label{eq:output-state-entangled-input-n-photons}
\end{align}
Taking the squared norm gives the bunching probability
\begin{align}
P^\kappa_{ent}
=
\eta(1-\eta)\frac{2(q-2)!}{q^{q-2}}.
\end{align}
Comparing this probability with its counterpart for indistinguishable photons, Eq.~\eqref{eq:indist_bunching_general_q}, we obtain the enhancement ratio
\begin{equation} 
\label{eq:Ratio_q}
R(q)
=
\frac{2q\eta}{(q-1)\left((q+1)\eta^q+1 \right)}.
\end{equation}
Optimizing over the beam splitter transmittance gives 
\begin{equation}
\label{eq:eta_star}
    \eta^{*}=\frac{1}{(q^2-1)^{1/q}},
\end{equation} 
which provides the maximum enhancement ratio
\begin{equation}
\label{eq:best_Rq}
R^{*}(q)
=
\frac{2}{(q^2-1)^{1/q}},
\end{equation}
as shown shown in Fig.~\ref{fig:violation ratio_scaling_contstant}. In the large-$q$ limit, it behaves as
\begin{equation}
R^{*}(q)
=
2-\frac{4\ln q}{q}
+
O\!\left(\frac{(\ln q)^2}{q^2}\right).
\end{equation}
Thus, the ratio approaches the constant value $2$ as the number of photons increases. In the next section, we show that this limitation can be overcome by relaxing the constraint of having one photon per input mode, leading instead to a linear scaling for $R^{*}(q)$.

We note that the input state of Eq.~\eqref{eq:entangled_input_sate_any_q} corresponds to the maximal ratio $\lambda_{\max}(\mathscr{C}^{\bm{r}^*}(H))/\perm{H}$ achievable within the internal-occupation sector $\bm{r}^*=(n-2,2)$ from 4 up to 25 photons, as shown in Fig.~\ref{fig:violation ratio_scaling_contstant}. We leave it as an open question whether this family of input states leads to the maximal possible enhancement of multimode bunching for the family of interferometers considered in our work. This claim could, in principle, be tested by checking the largest eigenvalue of the Schur power matrix for this parametrized family of positive semidefinite Hermitian matrices $H$. However, this would require diagonalizing a $n!\times n!$ matrix for all possible $\eta$ values, which is computationally very expensive.

\subsection{Mechanism for entanglement-enhanced bunching}

The mechanism behind the entanglement-enhanced bunching is analogous to that identified in Section~\ref{sec:Mechanism_ent_enh}, but becomes more effective in the present construction. Here, the Fourier suppression law leads to an entangled component with exactly one photon in mode $0$. All remaining photons occupy mode $1$, whereas two photons occupied mode $0$ in the five-photon construction described in the previous section. Consequently, only one photon from the Fourier interferometer enters the beam splitter through mode $0$, so that the component that contributes to multimode bunching in $\kappa$ acquires a factor $\eta(1-\eta)$ in its probability. In contrast, when the input state is a set of indistinguishable photons, the component of the NOON state in Eq.~\eqref{eq:noon_any_q} where all $q$ photons occupy mode $0$ acquires the factor $\eta^q(1-\eta)$, asymptotically suppressing the contribution of this component to the bunching probability. Again, it is instructive to note that this is precisely the component that would otherwise dominate the bunching probability, since the corresponding output configuration with all $(q+1)$ photons bunching in mode $0$ benefits from a bosonic enhancement factor of $(q+1)$ compared with the other NOON component. This effect explains the choices of the states $\ket{a}$ and $\ket{b_k}$, which have the necessary symmetry under the action of the cyclic shift to change the allowed output patterns after the Fourier interferometer as described above. However, this does not explain the specific choice of the coefficients $\alpha$ and $\beta_k$, since different values of these coefficients would lead to the same occupation pattern after the Fourier interferometer. The second key ingredient is therefore the optimization of the interference through these coefficients. The coefficients $\beta_k$ are chosen to maximize constructive interference among the contributions supported on modes $0$ and $1$ after the Fourier interferometer. In turn, $\alpha$ is chosen such that the reduced two-photon state entering the beam splitter is supported entirely on the symmetric subspace of the internal states. These two photons are therefore effectively indistinguishable for the spatial measurement, which maximizes their bunching after the beam splitter in mode $0$. Together, these choices maximize the constructive interference and, consequently, the final bunching probability.

Let us note finally that, in the asymptotic limit, the construction discussed here is better than the direct generalization of the construction discussed in Sec.~\ref{sec:Anomalous_bunching_with_5_particles}. The reason why the previous construction leads to a larger enhancement ratio for $n=5$ (and only in this case) does not stem from a more favorable action of the beam splitter (i.e., a stronger attenuation of the NOON state), but rather from the larger bunching ratio that is already achieved after the Fourier interferometer. Indeed, for $q=4$, the present construction yields $R_q^{\mathrm{F}}=2/3$ after the Fourier interferometer, whereas the five-photon construction of the previous section reaches $R^\mathrm{F}=19/21$ at the same stage.

\section{Linear scaling of the enhancement ratio}
\label{sec:Overcome_the_linear scaling}

The construction of the previous section yields an enhancement ratio that is upper bounded by two. It is natural to ask whether exploiting the mechanism underlying entanglement-enhanced bunching could lead to higher asymptotic ratios. In fact, it has been shown that linearly increasing ratios are even possible without entanglement, using product input states of partially distinguishable photons \cite{bosonbunching}. In this section, we show that by considering the same interferometer with a modification to the input state it is possible to further enhance the multimode bunching probability relative to the behavior of indistinguishable photons. This requires a simpler entangled state but the injection of $l$ photons into mode $A$ instead of a single one. This modification significantly increases the bunching enhancement ratio, but it seems at first sight to leave the framework of one photon per spatial input mode. However, this framework can be recovered by preparing the $l$-photon state in input mode $A$ from $l$ distinct input modes, via an additional interferometer and postselection. Precisely,  we consider an $l$-mode interferometer acting on mode $A$ and on $(l-1)$ additional modes. Injecting one indistinguishable photon in each of these $l$ input modes and postselecting the event in which all of them bunch into mode $A$ prepares the input states considered in this section. Since this preliminary postselection contributes the same multiplicative factor to both the indistinguishable and entangled bunching probabilities, it does not affect the bunching enhancement ratio.

\subsection{Indistinguishable photons}
The fully indistinguishable input state is
\begin{align}
\ket{\Psi_{ind}^{\mathrm{in}}}
=
\frac{\hat{a}_A^{\dagger\,l}}{\sqrt{l!}}\,
\prod_{i=0}^{q-1}\hat{a}_i^\dagger
\ket{0}.
\end{align}
After the Fourier interferometer, and after subsequent projection onto the bunching modes $\kappa$, the corresponding states are
\begin{align}
\ket{\Psi_{ind}^{\mathrm{F}}}
&=
\frac{1}{q^{q/2}}
\frac{\hat{a}_{A}^{\dagger\,l}}{\sqrt{l!}}
\left(
\hat{a}_0^{\dagger q}
-
(-1)^q \hat{a}_1^{\dagger q}
\right)
\ket{0},
\\
\ket{\Psi_{ind}^{\kappa}}
&=
\sqrt{\frac{(1-\eta)^l}{l!\,q^{q}}}\,
\left(
\sqrt{\eta^q}\,\hat{a}_{0}^{\dagger\,(q+l)}
-
(-1)^q \hat{a}_{0}^{\dagger\,l}\hat{a}_1^{\dagger\,q}
\right)
\ket{0}.
\end{align}
The bunching probability after the Fourier interferometer is the same as in the previous section, while the final bunching probability is
\begin{equation} 
P^\kappa_{ind}
=
\frac{(1-\eta)^{l}}{q^q}
\left(
\eta^q
\frac{(l+q)!}{l!}
+
q!
\right).
\end{equation}
Injecting $l$ photons into mode $A$, rather than a single photon as in the previous section, increases the bosonic enhancement of the component in which all photons bunch into mode $0$, with the normalization factor increasing from $(q+1)!$ to $(q+l)!/l!$. However, this is precisely the component that can be strongly suppressed by the beam splitter through the factor $\eta^q$. This imbalance creates the possibility of increasing the ratio.

\subsection{Entangled photons}
\label{sec:Overcome_the_linear scaling_ent}
To achieve a linear scaling of the ratio, it is sufficient to generalize only the state $\ket{a}$ introduced in the previous section, without including the states $\ket{b_k}$. This leads to a simpler entangled input state. In this generalization, the single photon in mode $A$ is replaced by $l$ photons sharing the same internal state. The resulting input state is
\begin{equation} 
\ket{\Psi_{ent}^{\mathrm{in}}}
=
\frac{1}{\sqrt{q}}\,
\frac{\hat{a}^{\dagger\,l}_{AV}}{\sqrt{l!}}
\sum_{i=0}^{q-1}
\omega^i\,
\hat{a}_{iV}^\dagger
\prod_{j \neq i}
\hat{a}_{jH}^\dagger
\ket{0}.
\end{equation}
This state propagates through the Fourier interferometer in the same way as in the previous section, yielding
\begin{equation}
\ket{\Psi^{\mathrm{F}}_{ent}}
=
\sqrt{\frac{1}{q^{(q-1)}}}\,
\frac{\hat{a}^{\dagger\,l}_{AV}}{\sqrt{l!}}\,
\hat{a}^{\dagger\,(q-2)}_{1H}
\left(
\hat{a}^\dagger_{0V}\hat{a}^\dagger_{1H}
-
\hat{a}^\dagger_{0H}\hat{a}^\dagger_{1V}
\right)
\ket{0}.
\end{equation}
After the beam splitter, we obtain
\begin{align} 
\ket{\Psi^{\kappa}_{ent}}
&=
\sqrt{\frac{\eta(1-\eta)^l}{q^{(q-1)}}}\,
\frac{\hat{a}^{\dagger\,l}_{0V}}{\sqrt{l!}}\,
\hat{a}^{\dagger\,(q-2)}_{1H}
\left(
\hat{a}^\dagger_{0V}\hat{a}^\dagger_{1H}
-
\hat{a}^\dagger_{0H}\hat{a}^\dagger_{1V}
\right)
\ket{0},
\\
P_{ent}^\kappa
&=
\eta(1-\eta)^l
\frac{(q-2)!}{q^{(q-1)}}
\left(
(l+1)(q-1)
+
1
\right).
\end{align}The presence of the $l$ additional photons in mode $A$ decreases both contributions by the common factor $\eta(1-\eta)^l$. However, it also increases the probability of the term in which the photon exiting the Fourier interferometer in mode $0$ is vertically polarized, through the additional factor $(l+1)$. Combining this expression with the indistinguishable reference probability derived above gives the  ratio
\begin{equation}
R
=
\frac{
\eta\bigl((l+1)(q-1)+1\bigr)
}{
(q-1)
\left(
\frac{(q+l)!}{l!\,q!}\eta^q+1
\right)}.
\end{equation}
The optimal transmittance now depends on both $l$ and $q$, and is given by
\begin{equation} 
\eta^*
=
\left(
\frac{q!\,l!}{(q-1)(q+l)!}
\right)^{1/q}.
\end{equation}
This yields the optimized  ratio
\begin{equation} 
R^{*}(q,l)
=
\frac{l(q-1)+q}{q}
\left(
\frac{l!\,q!}{(q-1)\,(q+l)!}
\right)^{1/q}.
\end{equation}
\begin{figure}[t]
    \centering
    \includegraphics[width = 0.5\textwidth]{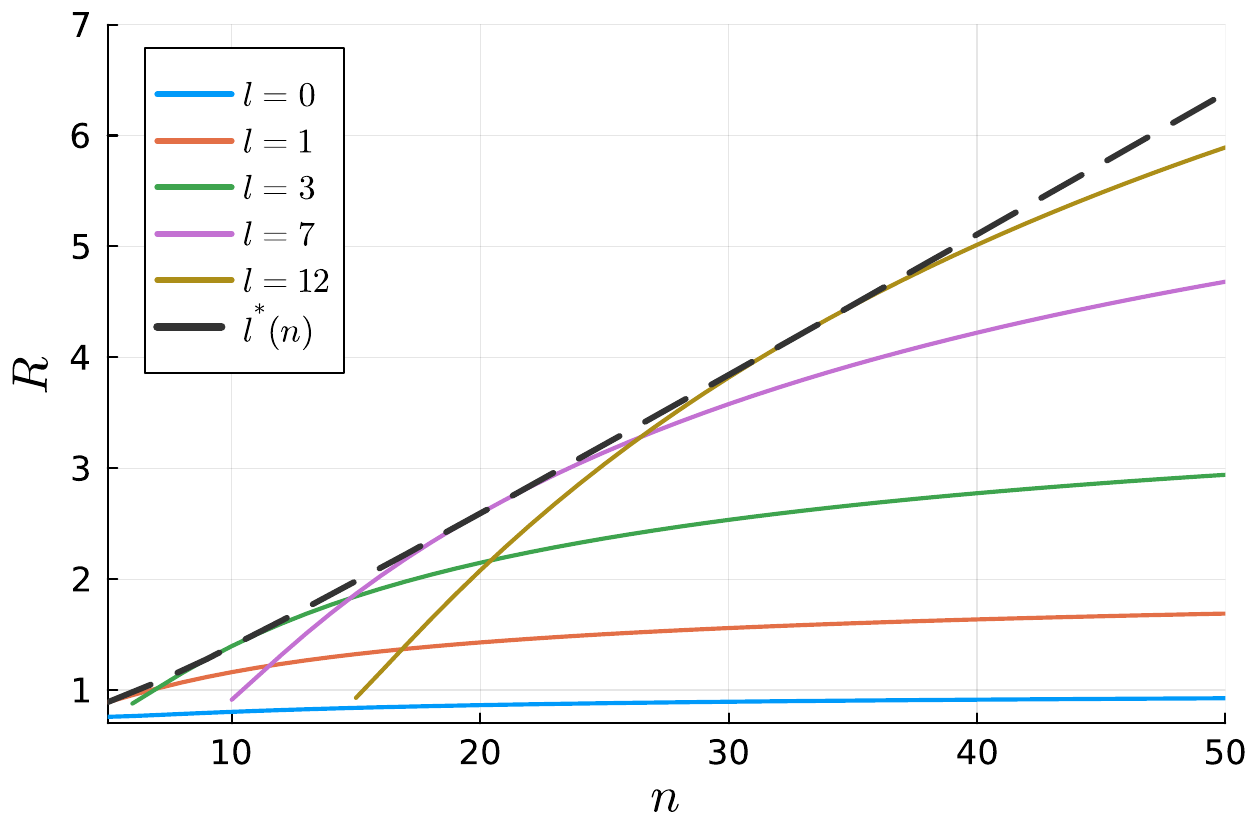}
    \caption{\justifying 
Enhancement ratio $R^{*}$ as a function of the total number of photons $n=q+l$, where $q$ photons enter the Fourier interferometer and $l$ photons are injected into the additional mode $A$. The solid curves show $R^{*}(q,l)$ evaluated at the optimal beam splitter transmittance $\eta^{*}$ for fixed values of $l$. For $l=0$, the ratio remains below one, so that no enhanced bunching occurs. For $l=1$, one recovers the one-photon-per-mode setting; the ratio tends to $2$ in the large-$n$ limit, as in the previous construction, but remains below the larger ratio obtained there. The black dashed curve corresponds to the optimized choice $l^{*}(n)$, obtained numerically in Appendix~\ref{app:distribut_the_photon} under the constraint of fixed total photon number. This optimized choice yields an asymptotically linear scaling, whereas for fixed $l$ the ratio tends to a constant in the large-$n$ limit.
}
\label{fig:violation ratio_sevral_photon_in_A}
\end{figure}
This last equation raises the question of how, for a fixed total number of photons $n=q+l$, the photons should be distributed between the additional mode $A$ and the Fourier interferometer. To obtain a linear scaling, it is sufficient to choose $l^{*}(n)$ as the nearest integer to $a n+b\ln(n)+c$, where numerical optimization gives $a\approx0.3942$, $b\approx-0.1721$, and $c\approx-0.4792$ (see the Code availability section). Fig.~\ref{fig:violation ratio_sevral_photon_in_A} shows the value of $R^{*}$ for several fixed values of $l$, as well as for the optimized choice $l^{*}(n)$. Using this optimized value, and following the derivation of Appendix~\ref{app:distribut_the_photon}, we obtain in the large-$q$ limit
\begin{equation}
R^{*}(n)
=
(1-a)a^{\frac{1}{(1-a)}}n +O(\ln(n)),
\end{equation}
which gives $R^{*}(n)\approx0.1303\,n +O(\ln(n))$. This yields a linear scaling of the  ratio, as shown in Fig.~\ref{fig:violation ratio_sevral_photon_in_A}. It is important to note that although $R^{*}$ grows linearly with $n$, the corresponding absolute bunching probabilities vanish in the large-$n$ limit. 

\section{Conclusion}
\label{sec:Conclusion}


Motivated by the challenge of understanding the enhancement of boson bunching due to entanglement, we have revisited the connection between multimode bunching probabilities and the Permanent-On-Top conjecture. Specifically, we have introduced a simple procedure for constructing entangled input states that outperform the state of fully indistinguishable photons. Our construction originates from the existence of counterexamples to Pate's conjecture -- a weaker form of the Permanent-On-Top conjecture -- and yields input states with fewer terms in superposition than the general construction based on the $n!\times n!$ Schur power matrix. In particular, it appears that counterexamples to Pate's conjecture can be used to construct polarization-entangled photonic state that lead to a higher two-mode bunching probability than indistinguishable photons in certain interferometers.

Starting from a counterexample due to Tran, we have constructed an explicit five-photon scheme based on a four-mode Fourier interferometer supplemented by a beam splitter that couples an auxiliary mode. For a suitable polarization-entangled input state, the bunching probability in a two-mode output subset exceeds that of the corresponding state of five fully indistinguishable photons by about 4\%. We subsequently generalized this construction to larger schemes. In the one-photon-per-input-mode setting, the same architecture with a $q$-mode Fourier interferometer yields an explicit family of entangled states whose enhancement ratio approaches $R^{*}=2$ in the large-photon-number limit. By allowing several photons in the additional mode (or, equivalently, by supplementing the setup with an additional unitary and postselection to stay within the one-photon-per-input-mode configuration), the enhancement ratio can be made to grow linearly with the total photon number, although the corresponding absolute bunching probabilities vanish asymptotically. 

These constructions also reveal that the enhancement arises from the interplay between the structure of the interferometer and that of the entangled input state. Specific symmetries in the entangled state combined with the suppression laws of the Fourier interferometer produce quite different occupation patterns for the considered entangled state and the product state of indistinguishable photons. Then, the constructive interference of the different components of the entangled output state after the Fourier interferometer explains how entanglement enhances two-mode bunching in this setting.


We leave open the question of devising a procedure to construct the entangled states required to observe this entanglement-enhanced bunching effect. While protocols to entangle photons are often probabilistic and require ancillary photons, a promising direction is the possibility of deterministic entanglement generation by exploiting the entanglement between the generated photons and the spin degrees of freedom of quantum dot sources \cite{coste2023high}. Experimental studies of linear interference with complex entangled input states should become feasible in the near-term, so we hope our work finds broader applications photonic quantum technologies. 

\section*{Code availability}
\label{sec:code_availability}
Numerical simulations were performed using the package \textsc{Permanents.jl} \cite{seron2023permanentsjl,seron2022bosonsampling}. The source code used to generate the figures in this paper and perform the numerical optimization described in Section~\ref{sec:Overcome_the_linear scaling_ent} is available  on \href{https://}{github}.

\section*{Note added}
After completion of this work, Y. Lavi has posted a computer-assisted proof of the POT conjecture for $4\times 4$ positive semidefinite Hermitian matrices~(see Theorem~3.1 in~\cite{Lavi2026}). Combined with the proof by Bapat and Sunder for $n\times n$ matrices with $n\leq 3$~\cite{bapat1986extremal}, this establishes that, for up to four photons, no internal state may yield a higher multimode bunching probability than that of fully indistinguishable photons. The five-photon construction of Section~\ref{sec:Anomalous_bunching_with_5_particles} therefore realizes entanglement-enhanced multimode bunching with the minimum possible number of photons.

\section*{Acknowledgments}
We are grateful to Ernesto F. Galvão, Marco Robbio,  and Benoit Seron for useful discussions. L.P. is a FRIA grantee of the Fonds de la Recherche Scientifique -- FNRS. L.P. also acknowledges support from the Fonds David et Alice Van Buuren and the Fondation Jaumotte-Demoulin.  L.N. acknowledges support from FCT-Fundação para a Ciência e a Tecnologia (Portugal) via the Project No. CEECINST/00062/2018 and from the European Union’s Horizon Europe Framework Programme (EIC Pathfinder Challenge
project Veriqub) under Grant Agreement No. 101114899. N.J.C. acknowledges support from the Fonds de la Recherche Scientifique–FNRS (Belgium) under Grant No.~T.0060.26 as well as project CHEQS within the Excellence of Science (EOS) program.

\bibliographystyle{unsrt}
\bibliography{main}

\onecolumngrid

\appendix

\section{Single-mode boson bunching is maximized by indistinguishable particles}
\label{app:single_mode_is_maximized}

Consider the single-mode bunching event in which all particles are detected in output mode $k$. In this case, the matrix $H$ has entries $H_{i,j}=U^{*}_{k,i}U_{k,j}$ for all $i,j$. We show that the bunching probability cannot exceed $\perm{H}$, which is attained by a permutation-invariant internal state. It therefore suffices to prove that
\begin{equation}
    \lambda_{\max}(\pi(H))=\perm{H}.
\end{equation}
For any $\epsilon,\sigma\in S_n$, we have
\begin{equation}
\pi_{\epsilon,\sigma}(H)
=
\prod_{i=1}^n H_{\epsilon(i),\sigma(i)}
=
\prod_{i=1}^n U_{k,\epsilon(i)}^{*}U_{k,\sigma(i)}
=
\prod_{i=1}^n |U_{k,i}|^2.
\end{equation}
Thus, all entries of the matrix $\pi(H)$ are identical. Hence, $\pi(H)$ has rank at most one. Its unique potentially nonzero eigenvalue is $n!\prod_{i=1}^n |U_{k,i}|^2$. Moreover, every term in the permanent expansion of $H$ is equal to $\prod_{i=1}^n |U_{k,i}|^2$, so that $\perm{H}=n!\prod_{i=1}^n |U_{k,i}|^2$. Consequently, for any single-mode boson-bunching event, we have $\lambda_{\max}(\pi(H))=\perm{H}$.

\section{Multimode bunching probability for entangled internal states}
\label{app:Pate_conj}

We consider an $n$-photon input state with one photon in each spatial input mode.
The internal state of each photon is expanded in an orthonormal basis
$\{\ket{h}\}_{h=1}^L$. Let
$
\bm{r}=(r_1,\ldots,r_L),
$
with
$
\sum_{h=1}^L r_h=n,
$
denote an internal occupation vector of the internal states. For a fixed $\bm{r}$, we denote by
\begin{equation}
\bm{\alpha}=(\alpha_1,\ldots,\alpha_L)
\end{equation}
an ordered collection of pairwise disjoint subsets of $\{1,\ldots,n\}$ such that $|\alpha_h|=r_h$ for every $h$. The corresponding internal state assignment is defined by
$\ket{\phi_i^{\bm{\alpha}}}=\ket{h}$ if $i\in \alpha_h$. With this notation, the input state in first quantization is written as
\begin{equation}
\ket{\Psi^{\rm in}}
=
\frac{1}{\sqrt{n!}}
\sum_{\sigma\in S_n}
\sum_{\bm{r}\in\mathcal{R}_n}
\sum_{\bm{\alpha}\in\mathcal{A}_{\bm{r}}}
C_{\bm{\alpha}}
\bigotimes_{i=1}^n \ket{\sigma(i),\phi_{\sigma(i)}^{\bm{\alpha}}},
\end{equation}
where the constraint $|\alpha_h|=r_h$ is implicit in the sum over $\bm{\alpha}$ and $S_{n}$ is the symmetric group. The interferometer acts only on the spatial degree of freedom. Its single-particle action is
\begin{equation}
\hat u\ket{i,\phi}
=
\sum_{k=1}^m U_{k,i}\ket{k,\phi}, \quad \forall \phi .
\end{equation}
The corresponding $n$-photon transformation is $\hat U=\hat u^{\otimes n}$. The probability that all photons exit in a given subset of output modes $\kappa$ is
\begin{equation}
\label{eq:Proba_bunch_initial}
P^\kappa
=
\bra{\Psi^{\rm in}}
\left(\hat u^\dagger \hat\pi^\kappa \hat u  \right)^{\otimes n}
\ket{\Psi^{\rm in}},
\end{equation}
where $\hat{\pi}^\kappa=\sum_{k\in\kappa}\ket{k}\bra{k}$ is the one-photon projector onto the spatial modes in $\kappa$. By expanding the last expression, we get
\begin{align}
\label{eq:B5}
P^\kappa
&=
\frac{1}{n!}
\sum_{\eta,\sigma\in S_n}
\sum_{\bm{r}\in\mathcal{R}_n}
\sum_{\bm{\alpha},\bm{\beta}\in\mathcal{A}_{\bm{r}}}
C_{\bm{\alpha}}^* C_{\bm{\beta}}
\prod_{i=1}^n
\braAket{{\eta(i)}}{\hat{u}^\dagger\hat{\pi}^{\kappa} \hat{u}}{\sigma(i)}
\braket{\phi_{\eta(i)}^{\bm{\alpha}}}
{\phi_{\sigma(i)}^{\bm{\beta}}}.
\end{align}
Here, $\alpha$ and $\beta$ label the internal configurations in the bra and ket, respectively. By orthonormality of the internal basis, the product of internal overlaps in Eq.~\ref{eq:B5} can be nonzero only if the two configurations contain the same number of photons in each internal basis state. This is why both sums over assignments are restricted to the same occupation vector $\bm r$. Let us introduce $\hat{H}=\hat{u}^\dagger\hat{\pi}^{\kappa} \hat{u}$. Then the matrix $H$ is an $n\times n$ matrix with matrix elements
\begin{equation}
H_{i,j}
=
\sum_{k\in\kappa} U_{k,i}^* U_{k,j},
\end{equation}
so that 
$
\bra{\eta(i)}
\hat{u}^{\dagger}\hat{\pi}^{\kappa}\hat{u}
\ket{\sigma(i)}
=
H_{\eta(i),\sigma(i)}
$.
We define the matrix
\begin{equation}
G^{\bm{\alpha},\bm{\beta}}_{i,j}
=
\braket{\phi_i^{\bm{\alpha}}}{\phi_j^{\bm{\beta}}}.
\end{equation}
Note that if $\bm{\alpha}=\bm{\beta}$, $G^{\bm{\alpha},\bm{\beta}}$ reduces to a Gram matrix. With this definition, the previous equation becomes
\begin{align}
P^\kappa
&=
\frac{1}{n!}
\sum_{\eta,\sigma\in S_n}
\sum_{\bm{r}\in\mathcal{R}_n}
\sum_{\bm{\alpha},\bm{\beta}\in\mathcal{A}_{\bm{r}}}
C_{\bm{\alpha}}^* C_{\bm{\beta}}
\prod_{i=1}^n
\left(
H\odot G^{\bm{\alpha},\bm{\beta}}
\right)_{\eta(i),\sigma(i)},
\end{align}
where $\odot$ denotes the Hadamard product. By definition of the permanent, we have
$
\frac{1}{n!}
\sum_{\eta,\sigma\in S_n}
\prod_{i=1}^n
A_{\eta(i),\sigma(i)}
=
\perm{A},
$
so we obtain
\begin{equation}
P^\kappa
=
\sum_{\bm{r}\in\mathcal{R}_n}
\sum_{\bm{\alpha},\bm{\beta}\in\mathcal{A}_{\bm{r}}}
C_{\bm{\alpha}}^* C_{\bm{\beta}}
\operatorname{perm}
\left(
H\odot G^{\bm{\alpha},\bm{\beta}}
\right).
\end{equation}

We now exploit the structure of $G^{\bm{\alpha},\bm{\beta}}$. 
Since $\ket{\phi_i^{\bm{\alpha}}}=\ket{h}$ for $i\in\alpha_h$, one has explicitly
\begin{equation}
G^{\bm{\alpha},\bm{\beta}}_{i,j}
=
\begin{cases}
1, & \text{if } i\in\alpha_h \text{ and } j\in\beta_h \text{ for the same } h,\\
0, & \text{otherwise}.
\end{cases}
\end{equation}
Therefore, for each pair
$(\bm{\alpha},\bm{\beta})$, there exist permutation matrices $P_{\bm{\alpha}}$ and
$P_{\bm{\beta}}$ such that
\begin{equation}
P_{\bm{\alpha}}^{T}
G^{\bm{\alpha},\bm{\beta}}
P_{\bm{\beta}}
=
\bigoplus_{h=1}^L \mathbb{E}_{r_h},
\end{equation}
where $\mathbb{E}_{r_h}$ denotes the $r_h\times r_h$ matrix with all entries equal to one. Since the permanent is invariant under permutations of rows and columns, we have
\begin{align}
\operatorname{perm}
\left(
H\odot G^{\bm{\alpha},\bm{\beta}}
\right)
&=
\perm{
P_{\bm{\alpha}}^{T}
\left(
H\odot G^{\bm{\alpha},\bm{\beta}}
\right)
P_{\bm{\beta}}
}
=\perm{
\left(
P_{\bm{\alpha}}^{T} H P_{\bm{\beta}}
\right)
\odot
\left(\bigoplus_{h=1}^L \mathbb{E}_{r_h}\right)
}.
\end{align}
The Hadamard product with $\bigoplus_{h=1}^L \mathbb{E}_{r_h}$ keeps only the blocks connecting photons with
the same internal state. Therefore, the resulting matrix is block diagonal, and its
permanent factorizes as
\begin{equation}
\perm{
H\odot G^{\bm{\alpha},\bm{\beta}}
}
=
\prod_{h=1}^L
\perm{H[\alpha_h,\beta_h]},
\end{equation}
where $H[\alpha_h,\beta_h]$ is the $r_h\times r_h$ submatrix of $H$ which contains all the rows in $\alpha_h$
and columns in $\beta_h$. We use the convention
$\perm{\emptyset}=1$ when $r_h=0$. Finally, for each occupation vector $\bm{r}$, we define the matrix $\mathscr{C}^{\bm{r}}(H)$, whose rows and columns are indexed by the configurations $\bm{\alpha}$ and $\bm{\beta}$ in $\mathcal{A}_{\bm{r}}$, as follows:
\begin{equation}
\mathscr{C}^{\bm{r}}_{\bm{\alpha},\bm{\beta}}(H)= \prod_{h=1}^L
\perm{H[\alpha_h,\beta_h]}.
\end{equation}
The bunching probability takes the compact form
$P^\kappa
=
\sum_{\bm{r}}
\sum_{\bm{\alpha},\bm{\beta}}
C_{\bm{\alpha}}^*
\mathscr{C}^{\bm{r}}_{\bm{\alpha},\bm{\beta}}(H)
C_{\bm{\beta}}$.
Equivalently, if $\bm{C}^{\bm{r}}$ denotes the vector of coefficients
$C_{\bm{\alpha}}$ for fixed internal occupation vector $\bm{r}$, then
\begin{equation}
P^{\kappa}
=
\sum_{\bm{r}\in\mathcal{R}_n}
\left(\bm{C}^{\bm{r}}\right)^\dagger
\mathscr{C}^{\bm{r}}(H)
\bm{C}^{\bm{r}}.
\end{equation}

\section{Propagation of the general entangled state through the Fourier interferometer}
\label{app:through_fourier}

As established in the main text, the suppression law of the Fourier interferometer restricts the outputs of the states $\ket{a}$ and $\ket{b_k}$ to configurations in which one photon occupies spatial mode $0$ and the remaining $q-1$ photons occupy spatial mode $1$. Once this spatial occupation is fixed, the photon in mode $0$ can be either horizontally or vertically polarized. For the input state $\ket{a}$, the two possible output components are therefore proportional to
\begin{equation}
    \hat{a}_{AV}^{\dagger} \hat{a}_{0V}^{\dagger} \hat{a}_{1H}^{\dagger\,(q-1)}\ket{0},\qquad\text{and}\qquad
    \hat{a}_{AV}^{\dagger} \hat{a}_{0H}^{\dagger} \hat{a}_{1V}^{\dagger} \hat{a}_{1H}^{\dagger\,(q-2)}\ket{0}.
\end{equation}
Similarly, for the input states $\ket{b_k}$, the two possible output components are proportional to
\begin{equation}
\hat{a}_{AH}^{\dagger}\hat{a}_{0H}^{\dagger}\hat{a}_{1V}^{\dagger\,2}\hat{a}_{1H}^{\dagger\,(q-3)}\ket{0},\qquad\text{and}\qquad
\hat{a}_{AH}^{\dagger}\hat{a}_{0V}^{\dagger}\hat{a}_{1V}^{\dagger}\hat{a}_{1H}^{\dagger\,(q-2)}\ket{0}.
\end{equation}
We now determine the coefficient of each term written above. We use the Fourier convention $U_{r,s}=\frac{1}{\sqrt q}\omega^{rs}$, for $r,s\in\{0,\ldots,q-1\}$, where $\omega=e^{2\pi \mathrm{i}/q}$. We first compute the two amplitudes contributing to $\ket{a^{\mathrm{F}}}$:

\begin{align}
    \frac{1}{(q-1)!}\bra{0}(\hat{a}_{AV}\hat{a}_{0V} \hat{a}_{1H}^{(q-1)})\,\hat{U}\ket{a}&=\frac{1}{\sqrt{q}}\sum_{i=0}^{q-1}\omega^{i}U_{0,i}\prod_{j\neq i}U_{1,j}
    =\frac{1}{\sqrt{q}^{(q+1)}}\sum_{i=0}^{q-1}\prod_{j=0}^{q-1}\omega^{j}= \frac{q}{\sqrt{q}^{(q+1)}}\omega^{\sum_{j=0}^{q-1}j}=\frac{1}{\sqrt{q}^{(q-1)}}\omega^{q(q-1)/2} \nonumber\\
    &=\bigg(\frac{-1}{\sqrt{q}}\bigg)^{q-1}.
\end{align}
In the last step, we used the identity $\omega^{q(q-1)/2}=(-1)^{q-1}$. Using this identity once more, together with $\sum_{k=0}^{q-1}\omega^{rk}=q\delta_{r,0}$ for $r\in\{0,\ldots,q-1\}$, we obtain the second coefficient:
\begin{align}
    \frac{1}{(q-2)!}\bra{0}(\hat{a}_{AV} \hat{a}_{0H}\hat{a}_{1V} \hat{a}_{1H}^{(q-2)})\,\hat{U}\ket{a}&=\frac{1}{\sqrt{q}}\sum_{i=0}^{q-1}\omega^{i} \sum_{k\neq i}U_{0,k}\prod_{l\neq k} U_{1,l}=\frac{1}{\sqrt{q}^{(q+1)}}\sum_{i=0}^{q-1}\omega^{i}\sum_{k\neq i}\omega^{\sum_{l\neq k}l }\nonumber\\
    &=\frac{1}{\sqrt{q}^{(q+1)}}\sum_{i=0}^{q-1}\omega^{i}\sum_{k\neq i}(-1)^{(q-1)}\omega^{-k}=\frac{(-1)^{(q-1)}}{\sqrt{q}^{(q+1)}}\sum_{i=0}^{q-1}\omega^{i}(0-\omega^{-i})\nonumber\\
    &=\frac{(-1)^{(q-1)}}{\sqrt{q}^{(q+1)}}(-q)=-\bigg(\frac{-1}{\sqrt{q}}\bigg)^{(q-1)}.
\end{align}
Combining these two amplitudes yields
\begin{equation}
\ket{a^{\mathrm{F}}}=\bigg(\frac{-1}{\sqrt{q}}\bigg)^{(q-1)}\, 
\hat{a}^\dagger_{AV} \hat{a}^{\dagger\,(q-2)}_{1H}
\left(
\hat{a}^\dagger_{0V}\hat{a}^\dagger_{1H}
-
\hat{a}^\dagger_{0H}\hat{a}^\dagger_{1V}
\right)
\ket{0}.
\end{equation}

We now compute the two coefficients required to obtain $\ket{b_k^{\mathrm{F}}}$. The presence of two vertically polarized photons in the Fourier interferometer makes the calculation slightly more involved. Using the same two identities as above, we find
\begin{align}
\frac{1}{(q-2)!}\bra{0}
(\hat a_{AH}\hat a_{0V}\hat a_{1V}
\hat a_{1H}^{(q-2)})\,\hat U
\ket{b_k}&=
\frac{1}{\sqrt q}
\sum_{i=0}^{q-1}
\omega^i
\left(
U_{0,i}U_{1,i+k}
+
U_{1,i}U_{0,i+k}
\right)
\prod_{j\notin \{i,i+k\}}U_{1,j}
\nonumber\\
&=
\frac{1}{\sqrt{q}^{(q+1)}}
\sum_{i=0}^{q-1}
\omega^i
\left(
\omega^{i+k}+\omega^i
\right)
\omega^{\sum_{j\notin \{i,i+k\}}j}=
\frac{(-1)^{(q-1)}}{\sqrt{q^{(q-1)}}}
\left(1+\omega^{-k}\right)
\nonumber\\
&=
\left(-\frac{1}{\sqrt q}\right)^{(q-1)}
2\cos\left(\frac{k\pi}{q}\right)e^{-\mathrm{i}\pi k/q}.
\end{align}
Similarly,
\begin{align}
\frac{1}{(q-3)!\,2!}\bra{0}
(
\hat a_{AH}\hat a_{0H}
\hat a_{1V}^{2}
\hat a_{1H}^{(q-3)}
)\,\hat U
\ket{b_k}
&=
\frac{1}{\sqrt q}
\sum_{i=0}^{q-1}
\omega^i
U_{1,i}U_{1,i+k}
\sum_{l\notin \{i,i+k\}}
U_{0,l}
\prod_{j\notin \{i,i+k,l\}}U_{1,j}
\nonumber\\
&=
\frac{\omega^{\sum_{j=0}^{q-1}j}}{\sqrt{q}^{(q+1)}}
\sum_{i=0}^{q-1}
\omega^i
\sum_{l\notin \{i,i+k\}}
\omega^{-l}=-\frac{(-1)^{q-1}}{\sqrt{q}^{(q-1)}}
\left(1+\omega^{-k}\right)
\nonumber\\
&=-\left(-\frac{1}{\sqrt q}\right)^{(q-1)}
2\cos\left(\frac{k\pi}{q}\right)e^{-\mathrm{i}\pi k/q}.
\end{align}

Combining these two amplitudes, the component of $\ket{b_k}$ in the relevant Fourier output modes is
\begin{align}
\ket{b_k^{\mathrm{F}}}
=
\bigg(\frac{-1}{\sqrt{q}}\bigg)^{(q-1)}
2\cos\left(\frac{k\pi}{q}\right)e^{-\mathrm{i}k\pi/q}\,
\hat a^\dagger_{AH} \ad_{1V}\hat{a}^{\dagger\,(q-3)}_{1H}
\left(
\hat a^\dagger_{0V}\hat a^{\dagger}_{1H}
-\hat a^\dagger_{0H}\hat a^{\dagger}_{1V}
\right)
\ket{0}.
\end{align}
These expressions coincide with Eqs.~\eqref{eq:a^F_q} and~\eqref{eq:b^F_q} up to the global phase $(-1)^{q-1}$, which has no effect on the corresponding probabilities.

\section{Optimization of the entangled-state coefficients}
\label{app:select_coef}

The purpose of this appendix is to determine the coefficients $\beta_k$ appearing in Eq.~\eqref{eq:entangled_input_sate_any_q} that realize this optimal interference and thereby maximize the probability that all photons occupy modes $A$, $0$, and $1$ after the Fourier interferometer. For a fixed value of $\alpha$, these coefficients satisfy the normalization constraint
\begin{align}
\label{eq:constrain_normalization}
    \sum_{k=1}^{\lfloor \frac{q-1}{2} \rfloor}|\beta_k|^2=1-|\alpha|^2.
\end{align}
The optimization over the coefficients $\beta_k$ therefore reduces to maximizing the squared norm of the projected contribution $\sum_{k=1}^{\lfloor \frac{q-1}{2} \rfloor}\beta_k\ket{b^{\mathrm{F}}_k}$.
Using Eq.~\eqref{eq:b^F_q}, we obtain
\begin{equation}
\label{eq:state_optim}
    \sum_{k=1}^{\lfloor (q-1)/2 \rfloor}\beta_k\ket{b^{\mathrm{F}}_k}=2\sqrt{\frac{1}{{q^{(q-1)}}}}\left(\sum_{k=1}^{\lfloor (q-1)/2 \rfloor} 
    \beta_k\cos\left(\frac{k\pi}{q}\right)e^{-\mathrm{i}\pi\frac{k}{q}}
    \right)
    \ad_{AH}\, \ad_{1V}\, \hat{a}^{\dagger\,(q-3)}_{1H}
\left(
\ad_{0V}\,\ad_{1H}
-
\ad_{0H}\,\ad_{1V}
\right) \ket{0}.
\end{equation}
To maximize this norm, all terms in the sum must have the same phase. The phase of each $\beta_k$ must therefore compensate for the factor $e^{-\mathrm{i}\pi k/q}$, so that $\beta_k$ carries the phase factor $e^{\mathrm{i}\pi k/q}$.

It remains to determine the moduli of the coefficients. We define a vector $\bm{u}$ of length $\lfloor (q-1)/2 \rfloor$ with components
$u_k=\cos\left(\frac{k\pi}{q}\right),~\forall k$ and a vector $\bm{\beta}$ of the same length with components $|\beta_k|$. From Eq.~\eqref{eq:state_optim}, maximizing the bunching probability is equivalent to maximizing the scalar product $\bm{u}\cdot\bm{\beta}$ under the normalization constraint $\|\bm{\beta}\|^2=1-|\alpha|^2$. By the Cauchy--Schwarz inequality, this scalar product is maximal when $\bm{\beta}$ is parallel to $\bm{u}$. Hence,
\begin{equation}
    \beta_{k}=l\cos\left(\frac{k\pi}{q}\right)e^{\mathrm{i}\pi k/q},
\end{equation}
where $l$ is a positive constant fixed by the normalization condition. Namely,
$l=
    \sqrt{
    \frac{1-|\alpha|^2}
    {\sum_{k=1}^{\lfloor (q-1)/2 \rfloor}\cos^2\left(\frac{k\pi}{q}\right)}
    }.
$
Using the identity $
    \sum_{k=1}^{\lfloor (q-1)/2 \rfloor}
    \cos^2\left(\frac{k\pi}{q}\right)
    =
    \frac{q-2}{4}, $
which follows from the double-angle identity together with the root-of-unity relation
$
\sum_{k=0}^{q-1} e^{2\mathrm{i}\pi k/q}=0,
$
we obtain the optimal coefficients
\begin{equation}
    \beta_{k}
    =
    2\sqrt{\frac{1-|\alpha|^2}{q-2}}
    \cos\left(\frac{k\pi}{q}\right)e^{\mathrm{i}\pi k/q}.
\end{equation}
This optimal choice of the coefficients $\beta_k$ maximizes constructive interference among the contributions to configurations supported entirely on modes $0$ and $1$, while simultaneously maximizing destructive interference among those leading to configurations with photons outside $\kappa$.

\section{Symmetry condition for maximal bunching at the beam splitter}
\label{app:select_alpha}
In this appendix, we show that, after tracing out spatial mode $1$, choosing $\sqrt{(q-2)(1-|\alpha|^2)}=-\alpha$ makes the reduced polarization state of the two photons occupying spatial modes $A$ and $0$ \(0\) has support entirely within the symmetric subspace, thereby maximizing the single-mode bunching probability at the output of the beam splitter. For this choice, and up to a global phase the state after the Fourier interferometer reads
\begin{equation}
\ket{\Psi^{\mathrm{F}}_{ent}}
=\frac{\alpha}{\sqrt{q^{(q-1)}}}
\Big(
\ad_{AV} \ad_{0V} \hat{a}_{1H}^{\dagger\,(q-1)}
-
\ad_{AV} \ad_{0H} \hat{a}_{1H}^{\dagger\,(q-2)} \ad_{1V}
-
\ad_{AH} \ad_{0V} \hat{a}_{1H}^{\dagger\,(q-2)} \ad_{1V}
+
\ad_{AH} \ad_{0H} \hat{a}_{1H}^{\dagger\,(q-3)} \hat{a}_{1V}^{\dagger\,2}
\Big)
\ket{0}.
\nonumber
\end{equation}
We introduce the compact notation
$\ket{n_1}_{AH}\ket{n_2}_{AV}\ket{n_3}_{0H}\ket{n_4}_{0V}\ket{n_5}_{1H}\ket{n_6}_{1V}
=\ket{n_1,n_2;n_3,n_4;n_5,n_6}$, where each $n_i$ is a nonnegative integer for $i=1,2,3,4,5,6$. In this basis, the corresponding subnormalized density operator can be written as
\begin{align}
\rho^{\mathrm{F}}_{\mathrm{ent}}
=&\frac{|\alpha|^2}{q^{(q-1)}}
\left(
\sqrt{(q-1)!}\ket{0,1;0,1;q-1,0}
-
\sqrt{(q-2)!}\ket{0,1;1,0;q-2,1}
\right.
\nonumber\\
&\left.
-
\sqrt{(q-2)!}\ket{1,0;0,1;q-2,1}
+
\sqrt{2(q-3)!}\ket{1,0;1,0;q-3,2}
\right)
\nonumber\\
&\times
\left(
\sqrt{(q-1)!}\bra{0,1;0,1;q-1,0}
-
\sqrt{(q-2)!}\bra{0,1;1,0;q-2,1}
\right.
\nonumber\\
&\left.
-
\sqrt{(q-2)!}\bra{1,0;0,1;q-2,1}
+
\sqrt{2(q-3)!}\bra{1,0;1,0;q-3,2}
\right).
\end{align}
Tracing out the modes $1H$ and $1V$ associated with spatial mode $1$ yields
\begin{align}
\mathrm{tr}_{1}(\rho^{\mathrm{F}}_{ent})
=\frac{|\alpha|^2}{q^{(q-1)}}\Big(
(q-1)!
\ket{0,1;0,1}\bra{0,1;0,1}
+
2(q-3)!
\ket{1,0;1,0}\bra{1,0;1,0}
+
(q-2)!
\ket{0,1;1,0}\bra{0,1;1,0}\nonumber \\
+
(q-2)!
\ket{0,1;1,0}\bra{1,0;0,1}
+ 
(q-2)!
\ket{1,0;0,1}\bra{1,0;0,1}
+
(q-2)!
\ket{1,0;0,1}\bra{0,1;1,0}\Big).
\end{align}
To make this symmetry explicit, we use a compact polarization notation for the photons occupying spatial modes $A$ and $0$, with the first and second entries referring to modes $A$ and $0$, respectively:
\begin{equation}
\mathrm{tr}_{1}(\rho^{\mathrm{F}}_{ent})
=
\frac{|\alpha|^2}{q^{(q-1)}}\left(
(q-1)!
\ket{VV}\bra{VV}
+
2(q-3)!
\ket{HH}\bra{HH}
+
(q-2)!
\Big(
\ket{VH}+\ket{HV}
\Big)
\Big(
\bra{VH}+\bra{HV}
\Big)
\right).
\end{equation}
Each contribution in this decomposition is invariant under exchange of the two polarization subsystems. Thus, the reduced state is supported entirely on the symmetric subspace. Since single-mode bunching is maximized by a symmetric internal state, the condition $\sqrt{(q-2)(1-|\alpha|^2)}=-\alpha$ maximizes the probability that both photons exit the beam splitter in spatial mode $0$.

\section{Asymptotic enhancement ratio for the optimized photon distribution}
\label{app:distribut_the_photon}

We derive here the asymptotic behavior of the optimized ratio obtained in Section~\ref{sec:Overcome_the_linear scaling}. We first rewrite this ratio in terms of $l$ and $n$, where $l$ is the number of photons injected into mode $A$ and $n$ is the total number of photons:
\begin{equation} 
R^{*}(n,l)
=
\left((l+1) -\frac{l}{(n-l)} \right)
\left(
\frac{l!\,(n-l)!}{(n-l-1)\,n!}
\right)^{1/(n-l)}.
\end{equation}
According to the numerical optimization presented in the main text, we choose $l$ as the nearest integer to $an+b\ln(n)+c$. Therefore,
\begin{equation}
    \left((l+1) -\frac{l}{(n-l)} \right)=an+O(\ln (n)).
\end{equation}
Applying Stirling's approximation, i.e., $\ln(k!)=k\ln(k)-k+O(\ln(k))$, we obtain
\begin{equation}
    \frac{1}{(n-l)}\ln\left(
\frac{l!\,(n-l)!}{(n-l-1)\,n!}
\right)=\frac{1}{(1-a)}(a\ln(a)+(1-a)\ln(1-a))+O\left(\frac{\ln(n)}{n}\right).
\end{equation}
After exponentiation, this gives $
\left(
\frac{l!\,(n-l)!}{(n-l-1)\,n!}
\right)^{1/(n-l)}=(1-a)a^{\frac{a}{(1-a)}} +O(\frac{\ln(n)}{n})$. Combining these asymptotic expressions, we obtain
\begin{equation}
R^{*}(n)
=
(1-a)a^{\frac{1}{(1-a)}}n +O(\ln(n)).
\end{equation}

\end{document}